\documentclass[article]{aa}
\usepackage{graphicx}
\usepackage{natbib}
\usepackage{multirow}
\usepackage{amsmath}
\usepackage{txfonts}
\usepackage{orcidlink}
\usepackage{placeins}
\usepackage{float}

\def\deg{$^{\circ}$}
\def\degb{^{\circ}}

\def\HD181{HD\,181327}
\def\ain{$\alpha_{in}$}
\def\aout{$\alpha_{out}$}

\begin{document}
\title{JWST/MIRI coronagraph discovers an inner belt in the HD 181327 system}
\authorrunning{Courtoux M et al.}
\author{
    Margot Courtoux\inst{1,2}\thanks{Corresponding author : \texttt{mcourtoux@stsci.edu}},
    Anthony Boccaletti\inst{1}, 
    Eric Pantin\inst{3},
    Clément Perrot\inst{1},
    Daniel Rouan\inst{1},
    Philippe Thébault\inst{1},
    Quentin Kral\inst{1},
    Anne-Marie Lagrange\inst{1,4},
    Julien Milli\inst{4},
    Mathilde Mâlin\inst{2,5},
    Laurent Pueyo\inst{2},
    Jonas Wehrung-Montpezat\inst{1},
    Philippe Priolet\inst{4}
}
\institute{
\inst{1} LIRA, Observatoire de Paris, Université PSL, Sorbonne Université, Université Paris Cité, CY Cergy Paris Université, CNRS, 92195 Meudon, France \\ 
\inst{2} Space Telescope Science Institute, 3700 San Martin Drive, Baltimore, MD 21218, USA \\
\inst{3} Université Paris-Saclay, Université Paris Cité, CEA, CNRS, AIM, 91191, Gif-sur-Yvette, France\label{cea}\\
\inst{4} Univ. Grenoble Alpes, CNRS, IPAG, 38000 Grenoble, France \\
\inst{5} Department of Physics \& Astronomy, Johns Hopkins University, 3400 N. Charles Street, Baltimore, MD 21218, USA }

 \abstract
   {Debris disks trace the evolution of planetary systems and their architectures, in which the dynamical influence of planets can produce cavities and multiple belts. While most debris disks are observed at visible, near-IR and submillimeter wavelengths, the James Webb Space Telescope (JWST) now allows high-contrast imaging in the mid-IR providing new insights into these systems with potentially better sensitivity to cool planets.
   }
   {In this paper, we present new coronagraphic observations of \HD181 obtained with the Mid-InfraRed Instrument (MIRI) onboard the JWST. Our aim is to characterize the morphology of the inner regions of the debris disk by constraining its geometry and its brightness, and to search for potential planets that would explain the belt-like distribution of planetesimals.}
   {The observations were performed in the coronagraphic mode of the MIRI instrument at 11.4\,$\mu$m. To characterize the system surrounding \HD181, we develop a forward modelling pipeline combining the scattered-light and thermal emission of the disk, using the \texttt{pyGrater} code and the \texttt{STPSF} coronagraphic simulator. We build a grid of models to search for the best parameters reproducing the disk image, and we subtracted the best model from the observations to search for additional structures or point-like sources hidden by the disk emission.}
   {We unveil an inner belt at {$\sim$37\,au,} in addition to the well-known outer planetesimal belt at $\sim$88\,au. This inner component was not detected in previous observations neither with ALMA  nor with VLT/SPHERE, highlighting the unique capability of MIRI coronagraphy to reveal a new population of warm grains in debris disks that are otherwise inaccessible at these stellar separations. We also discuss the brightness asymmetry previously reported in the outer belt. In addition, an asymmetry is detected in the inner belt, which likely originate from an instrumental effect. We also discuss the possible presence of an intermediate belt at $\sim$50\,au, motivated by a ring-like feature in the data, but we find no significant evidence for an unknown yet additional structure.}
   {These MIRI observations provide access to a population of warm dust grains that complements previous high-contrast observations. Our approach demonstrates the potential of JWST/MIRI coronagraphy to constrain the inner regions of a planetary system, by carefully modelling the astrophysical source as well as the instrumental response.}

\titlerunning{\HD181 - Observations with MIRI/JWST}

\date{submitted to A\&A on September 28, 2026, accepted on December 3, 2026}

\maketitle
\nolinenumbers

\section{Introduction}
\label{Section:Intro}

Debris disks orbit main-sequence stars after most of the gas has dissipated and primordial dust has grown into kilometer-sized bodies. These nascent planetary systems are dominated by secondary dust grains produced by collisional cascades, spanning a large range of sizes (see \citealp{Hughes+2018} for a review). While debris disks were discovered from integrated photometry with IRAS, ISO and then Spitzer, spatially resolved observations were made possible with, on the one hand, high-contrast imaging in scattered light from the ground and from space (\citealp{Smith+1984, Weinberger+1999, Augereau+1999, Schneider+2014}), sensitive to very small grains, and on the other hand, with ALMA which is sensitive to millimeter size grains (\citealp{Dent+2014, Marino+2016, Marino+2018}). Only a handful of planetary systems such as $\beta$ Pictoris were imaged in the mid infrared (mid-IR, \citealp{Pantin+1997, Telesco+2005, Skaf+2023}) but now James Webb Telescope (JWST) can perform more precise observations, and reveals an unknown population of grains, in particular in the inner region at a few tens of au (\citealp{Boccaletti+2024}, \citealp{Malin+2024}, \citealp{Rebollido+2024}, \citealp{Rouan+2025}).

HD 181327 is a young (18.5\,Myr, \citealp{Miret_Roig+2020}) F5/6 V main sequence star in the $\beta$ Pic moving group \citep{mamajek+2004}, located at 47.6\,pc \citep{Gaia+2021}. It exhibits an infrared excess of $\sim0.2\%$ \citep{Lebreton+2012, Manning_Barlow_1998} and is surrounded by a debris disk that was detected in scattered light at 1.1\,$\mu$m with NICMOS on the Hubble Space Telescope (HST, \citealp{Schneider+2006}). Multi-wavelength observations from optical (\citealp{Stark+2014}) to far-IR \citep{Lebreton+2012} and submillimeter \citep{Marino+2016} reveal a dust ring of 85-90\,au radius and an inclination of 30.2 $\pm$ 1.0\,\deg\ \citep{Milli+2024}. 
Dust modelling suggests the disk is composed mainly of micron-sized particles at 85-105\,au, with porous amorphous silicates and carbonaceous material surrounded by ice mantles \citep{Chen+2008, Lebreton+2012}. However, the more recent analysis by \cite{Xie+2025} based on the 1-5\,$\mu$m reflectance spectrum from JWST/NIRSpec observations suggests a large amount of iron sulfide (FeS ($\geq$ 35\%) rather than amorphous carbon and confirms the presence of water ice. HST/STIS \citep{Stark+2014, Schneider+2006} and JWST/NIRCam \citep{Gaspar+2026} observations revealed an azimuthal density asymmetry in the western part of the main belt, which could be the result of a recent massive collision or interstellar medium warping \citep{Stark+2014}, potentially producing sub-micron grains outside collisional equilibrium \citep{Milli+2024, Kral+2015}. A related study on the HST/STIS data \citep{Schneider+2014} proposed that the asymmetry could be due to an unseen planetary companion. \cite{fox+2025} showed that this scenario could be explained by a planet of $\sim$ 2.5\,M$_J$ located at 61-64\,au at the same position angle as the asymmetry.

Although the main belt is well characterized, its inner regions remain poorly constrained. {However,}
\cite{Ren+2018} extracted emission from material interior to the main belt using a non-negative matrix factorization method for the post-processing. They suggested that this material could be dragged by the gas from the outer belt as explained by \cite{Marino+2016}, or by the Poynting-Robertson drag due to stellar radiation. However, no clear inner structures were directly imaged inward of the main belt, and the morphology of this inner material remains misunderstood.

Here, we present the first observations of \HD181 obtained with the coronagraph of the Mid-Infrared Instrument (MIRI) onboard JWST. Observations in similar conditions of the debris disk around the young star TWA 7 have led to the discovery of the lowest-mass planet imaged, TWA 7b \citep{Lagrange+2025}. In the following, Sect. \ref{Sect: Data} presents the observing setup and the data reduction of the MIRI observations. Sect. \ref{Sect:Model} describes the pipeline we developed to model the disk geometry and the effect of the coronagraph on the system. We discuss the results in Sect. \ref{Sect:Discussion} and summarize the main conclusions and perspectives of this work in Sect. \ref{Sect:Conclusions}.

\section{Observations and data reduction}
\label{Sect: Data}

\subsection{Observations}
\HD181 (V=7.04, K=5.91, W3=0.127\,Jy) was observed on Sep. 4th, 2023, under program PID\#3662 (PI: A.-M. Lagrange), with the JWST/MIRI's Four Quadrant Phase Mask (4QPM, \citealp{Rouan+2000}) coronagraph using the F1140C filter configuration \citep{Boccaletti+2015, Boccaletti+2022}. Table \ref{tab:log} provides the observing log. We obtained two visits at two roll angles for the target (7$^{\circ}$ apart), and a single visit on the reference star HD\,203010 (V=6.38, K=3.52, W3=1.2\,Jy). The latter was observed with the 9-points small grid dither (SGD, \citealp{Lajoie+2016}) to introduce pointing diversity and to optimize subtraction of the diffraction pattern of the target star. 
In order to optimize observing time, and since the reference star requires 9 dither positions, we selected on purpose a reference star of which the WISE:W3 flux density (used as a proxy for F1140C)
{is a factor of 10 brighter than \HD181.}

Coronagraphic sequences supplemented with background observations at two dither positions {allowed us} to subtract the instrumental (namely the 'glow stick' artifact; \citealp{Boccaletti+2015}) and sky background at once, but also some detector artifacts that are not modelled in the ETC, such as pixel resets \citep{Morrison+2023}.

\begin{table*}[th!]
\begin{center}
\caption{MIRI observation log} 
\label{tab:log}.
\begin{tabular}{llllllllll}
\hline \hline
date  &  filter & object   &  type     & obs id  & N$_{group}$ & N$_{int}$ & N$_{dither}$ & T$_\mathrm{exp}$   & V3PA                       \\
(month/day/year)                 &        &          &           &         &             &           &        &  per dither (s) & $^{\circ}$ \\  
\hline
04/09/2023 & F1140C & \HD181      & TARG     & obs 6  & 500 & 60  & 1 & 7205 &  59.59  \\
04/09/2023 & F1140C & \HD181      & TARG     & obs 7  & 500 & 60  & 1 & 7205 &  66.60 \\
04/09/2023 & F1140C & \HD181      & BGD      & obs 8  & 500 & 60  & 2 & 7205 & - \\
04/09/2023 & F1140C & HD\,203010  & REF      & obs 9  & 500 & 3   & 9 & 360  & 31.04 \\
04/09/2023 & F1140C & HD\,203010  & BGD      & obs 10 & 500  & 3   & 2 & 360  &  -\\
\hline
\end{tabular}
\tablefoot{From left to right: date/time, filter, name of the object, type of object (target or reference, or background image), identifier of the sequence, number of groups, number of integrations, number of dither positions (9 is for the SGD, 2 is for the background), total exposure time per dither, position angle of the V3 reference axis.}
\end{center}
\end{table*}

\subsection{Data reduction}
Data are retrieved from the Mikulski Archive for Space Telescopes (MAST\footnote{\url{https://mast.stsci.edu/portal/Mashup/Clients/Mast/Portal.html}}). We started from the \texttt{rate} files in DN/s and ran the jwst pipeline version 1.16.1 with CRDS reference files 1303 to produce photometrically calibrated data in MJy/sr, omitting the flat-field correction, which is not relevant for these coronagraphic data because of diffraction effects along the 4QPM's transitions \citep{Boccaletti+2024}. 

The data reduction process is fully documented in previous works \citep{Boccaletti+2024, Malin+2024, Malin+2025, Rouan+2025}. To reject contaminants, we built the master background from the minimum of the two dithered background images at each pixel position. Then, we applied a $\sigma-$clipping to all pixels whose values are larger than 3$\sigma$ relative to the 8 nearest pixels, and we replaced them with the median of these neighbours.

Before applying the reference star differential imaging (RDI) algorithm to suppress the diffraction, it is important to note that the reference images cannot be simply shifted to align them with the science coronagraphic images. With a 4QPM coronagraph, small differences in the stellar pointing behind the coronagraphic mask can modify the residual diffraction pattern non-linearly, and so shifting the images afterwards cannot fully account for these variations.

\begin{figure*}
    \centering
    \resizebox{\hsize}{!}{\includegraphics{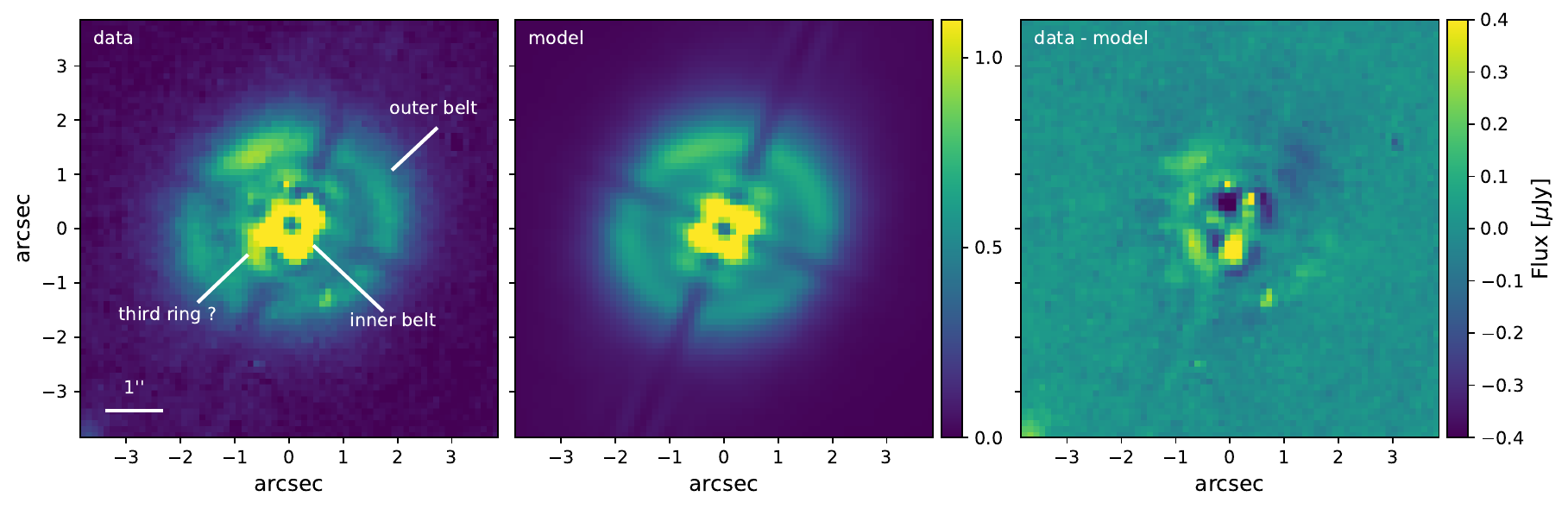}}    \caption{\textbf{Left} : MIRI coronagraphic image at F1140C of the disk of \HD181 in roll 2. North is up, east is left. \textbf{Middle}: Combined model of the inner and outer belts with the lowest $\chi^2$ value. The parameters of this model are summarized in Tab. \ref{tab:best_params}. The colorbar is the same for the left and middle panels, and the flux is given in $\mu$Jy. \textbf{Right}: Residual map between the data and the best model. The colorbar is scaled to show the additional features. North is up, east is left.}
    \label{fig:best_models}
\end{figure*}

To subtract the stellar diffraction pattern, we considered several approaches to take advantage of the SGD. Standard methods rely on either determining the linear combination of the 9-point dithers with a minimization algorithm  (here we used the downhill simplex method to derive the coefficients of the combination), or with a principal component analysis \citep{Soummer+2012}. However, the disk of \HD181 significantly biases these methods, yielding unwanted oversubtraction of the astrophysical signal.
{To overcome this problem, we simply adopt a single subtraction using the dither with the smallest offset from the coronagraphic center. For this dither, we determined the scaling factor with the science target that minimizes the residual within a mask using the least-squares method. We test different masks to optimize the stellar diffraction subtraction. Finally, the mask that best reduces the over-subtraction while removing the stellar diffraction pattern is an annulus between 2.5\,\arcsec and 4\,\arcsec, which excludes the disks and the background sources. We obtained an optimal scaling factor between the reference star frame and the target star frame of 0.106.
The results are presented in Fig. \ref{fig:best_models} for roll 2. We did not combine the two rolls, given that roll 1 has a significantly poorer quality (Fig. \ref{fig:roll1}) due to a mismatch between the star and the reference frames. In the following, we only analyse the image at roll 2. Appendix \ref{appendix:sources} presents the full field of view (FoV), including all detected sources. }

\subsection{Image analysis}

The disk image {(Fig.\ref{fig:best_models})} contrasts with previous observations. 
While the formerly known outer belt is detected at about $1.65\,''$ ($\sim$90\,au) in the MIR regime, a clear signal is also present inside the cavity, at about $0.5\,''$ from the star. This is reminiscent of other young systems \citep{Boccaletti+2024, Malin+2024}, harbouring an inner warm dust component. {The angular extent of this component ($\sim$0.5\,\arcsec) is close to the diffraction limit at 11.4\,$\mu$m ($\sim$0.36\,\arcsec), corresponding to 1.3\,$\lambda$/D, resulting in residual stellar diffraction leaking around the coronagraph.}

We refer to this structure as an inner belt, which corresponds to a population of grains which has not been imaged before, neither with ALMA \citep{Marino+2016} nor with SPHERE \citep{Milli+2024}.

In addition, the fact that the signal of the putative inner disk appears rather face-on while the system (as measured in purely scattered light images) is inclined also confirms the diffractive nature of this disk image. In addition, the inner disk features an asymmetry in the southwestern part, of which we discuss the origin in the following (Sect. \ref{section:inner_asymm}).

\begin{figure*}
    \centering
    \resizebox{\hsize}{!}{\includegraphics{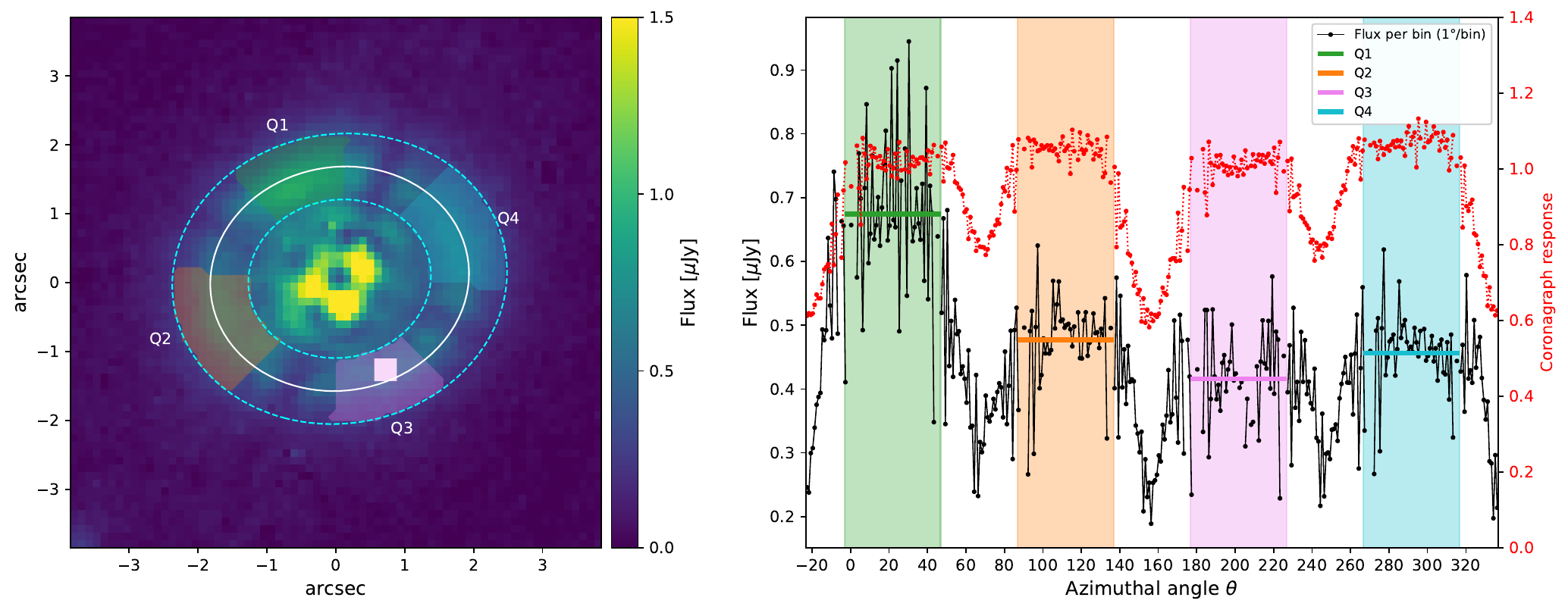}}
    \caption{Azimuthal flux profile of the outer belt, extracted within an annulus centred at 1.6\arcsec\ (white solid line in the left panel) with a radial width of 0.47\arcsec (cyan dashed line in the left panel). In the right panel, the black solid line represents the flux in 1\degr\ bins, while the red dotted line shows the instrumental response per bin, normalized by its median. The shaded colored regions denote the four quadrants and their respective mean fluxes. An azimuth of 0\degr\ corresponds to north.}
    \label{fig:flux_azim}
\end{figure*}

The outer belt features a brightness asymmetry in the northeastern part as presented in the residuals (Fig. \ref{fig:best_models}), similarly to what is observed in the visible and scattered-light \citep{Stark+2014, Gaspar+2026}. To quantify this asymmetry, we derived the azimuthal surface brightness of the outer belt. The flux was averaged within an annulus at 1.6\,\arcsec\ from the star with a radial width of 0.47\,\arcsec, and sampled in successive 1\,\degr\ azimuthal bins around the entire belt. The resulting profile is shown in Fig.~\ref{fig:flux_azim}. The belt flux is significantly attenuated near the transitions of the 4QPM. To quantify this effect, we use the coronagraph transmission map (Fig.~\ref{appendix:flat_map}) to derive the instrumental response of the coronagraphic mask (red dotted line in Fig.~\ref{fig:flux_azim}). We also computed the mean flux in each quadrant of the coronagraphic mask. To that aim, we divided the belt into four azimuthal sectors (Q1--Q4), each spanning 50\,\deg\, rather than 90\,\deg\, to avoid bias by the 4QPM mask transitions. We find that the sector selected in quadrant Q1 is brighter than the other sectors by approximately 40\%, which is consistent with Gemini South T-ReCS data from July 2006 at 18.3\,$\muup$m, in the thermal regime as for MIRI \citep{Chen+2008}.

We also note the presence of a third ring between the inner and outer belts, which we analyse in the next section. In the following, our objective is to constrain the geometrical and photometric properties of the various components in the disk of \HD181, relying on a disk model and a model of the instrument.

\section{Modelling the disk}
\label{Sect:Model}

\subsection{Emission disk model}
\label{section:thermal_emission_disk_model}

We make use of the \texttt{pyGrater}\footnote{\url{https://github.com/prioletp/pyGrater/}} Python package, which is an adaptation of the \texttt{GRaTeR} code described in \citet{Augereau+1999}. The code computes grain temperatures, scattering and emission efficiencies in Mie theory, spectral energy distributions (SEDs), and synthetic images of optically thin debris disks with parametric grain-size and radial distributions. It accounts for both scattered-light emission and thermal emission from dust grains in radiative equilibrium with the host star. 

The grain optical properties are computed from the optical constants of \citet{Laor&Draine+1993} using Mie theory, providing $Q_{abs}$, the absorption efficiency, and $Q_{sca}$, the scattering efficiency. The grain size distribution is assumed to follow a collisional power law with -3.5 exponent as a function of grain radius. The stellar properties used for the modelling are summarized in Tab. \ref{tab:stellar_params}. For each grain size, the flux is computed from the radiative equilibrium equation. The model produces synthetic flux maps in Jy. We provide details about the radiative transfer in Appendix \ref{appendix:scatt/thermal}.
{The} flux ratio between the thermal emission and the scattering of a belt varies naturally with the distance to the star, but is also a function of the minimum grain size, $a_{min}$. As a result, for the inner belt, the emission always dominates over scattering whatever the value of $a_{min}$, but for the outer belt both regimes are comparable for $a_{min}\approx$ 2\,$\mu$m. Therefore, for micron-sized dust particles, their scattering phase function would affect the azimuthal intensity variation in the outer belt.

The geometry of the disk {model} follows the one described in \citet{Augereau+1999}. Based on the MIRI observations of HD 181327, we model the disk as two components, each of which is a belt defined by three parameters: its characteristic radius $r_c$, and the two exponents, \ain\ and \aout, of the power laws defining the inner and outer slopes of the volumetric dust density $n$ : 

\begin{equation}
    n(r) \propto \left\{ \left( \frac{r}{r_c}\right)^{-2\alpha_{in}} + \left(\frac{r}{r_c}\right)^{-2\alpha_{out}} \right\}^{-\frac{1}{2}}
\end{equation}

We force the inclination to $30\,\degb$, the eccentricity to zero, and the Position Angle (PA) to 99\,\deg since these quantities are well defined in higher angular resolution data \citep{Stark+2014, Milli+2024}. Also, we fix the index of the grain size distribution to -3.5, corresponding to the theoretical collisional power law distribution \citep{Xie+2025, Milli+2024, Dohnanyi+1969}.

The mass of the disk is an input parameter that determines the absolute flux value. {Because the disk is optically thin, }these two quantities are directly proportional. {Therefore, we set the mass to 1\,M$_\oplus$ to generate the intensity maps, and we derive an estimate of the mass by comparing with the measured flux. This procedure is described in \cite{Perrot+2023}.}

We calculate a grid of synthetic images, including both scattered-light and thermal emission, for each belt independently. The final disk model is obtained by combining the two components with independent flux scaling factors. The parameter ranges explored in the grid are given in Tab.~\ref{tab:params}. For both components, we consider a wide range of inner and outer slopes. 
Given that the outer belt is well constrained from previous observations, we constrain the spatial range to be 80\,au - 95\,au, while for the formerly unknown inner belt we consider a large range varying from 10 to 50\,au.  We generate models with minimum grain sizes below the blow-out size, which is about 0.8\,$\mu$m for silicate grains \citep{Engler+2025}. This choice is motivated by the different minimum grain sizes inferred in previous studies. \cite{Lebreton+2012}, \cite{Engler+2025} and \cite{Xie+2025} found minimum grain size of around 1\,$\mu$m, although these measurements depends on the grain compositions. In contrast, in \cite{Milli+2024} smaller grains, around 0.1-0.2\,$\mu$m, are required to reproduce the polarized scattered-light emission, which is in line with the results of \cite{Thebault+2019} who showed that grains below the blowout size can in some cases significantly contribute to the flux up to the near-to-mid IR. We therefore consider the minimum grain size as a free parameter and explore values of a$_{min}$ between 0.1 and 1.5\,$\mu$m for the outer belt, while fixing the maximum grain size to 100\,$\mu$m. For the inner belt, the minimum grain size is set to 0.1\,$\mu$m.
{The grid of the inner belt contains 252 models, and the grid of the outer belt contains 1568 models.} As discussed in Sect. \ref{section:third_ring}, we investigate a third potential ring to account for the emission observed between the two belts. To limit the computational cost, we generate a reduced grid of models for this additional component, with the parameter ranges summarized in the last column of Tab.~\ref{tab:params}.
For the sake of simplicity, we assume that dust grains are composed of pure silicates for both inner and outer belts, although \citet{Xie+2025} suggested a mixture of silicates and iron-sulfur surrounded by an ice mantle for the outer belt. {The consequences of this choice are discussed in Appendix \ref{appendix:composition_mass}.}

\subsection{STPSF - Coronagraphic simulator}
We compute a true coronagraphic image of each disk model using a simulation pipeline based on the \texttt{STPSF} Python package \citep{Perrin+2014}.
Because the coronagraphic image formation is not a convolutive process, a correct estimation of the disk image requires propagating each point source of the disk model through the simulator, taking into account the telescope pupil, the F1140C filter, the 4QPM at 11.40\,$\muup$m, and the Lyot stop, as well as the various components of the wavefront errors. This operation is time consuming that it prevents us from performing MCMC analysis. Therefore, in practice,  we pre-compute a library of coronagraphic responses for a sample of positions in the field, regularly spaced, of which the input flux (before the coronagraph) is normalized to unity. We consider a grid of 200$\times$200 pixels with an oversampling factor of 2, which corresponds to half the MIRI detector pixel scale (0.055\,\arcsec), for both the coronagraphic images and the emission disk model. Next, the disk model is projected onto the library of coronagraphic images. Therefore, the final coronagraphic image of the disk is the sum of all the coronagraphic images, weighted by the disk flux at each pixel. Together with the coronagraphic image, we also calculate the non-coronagraphic image (equivalent to the model convolved with the point spread function) to estimate the coronagraph's attenuation and determine the disk's absolute flux.
Our results were cross-checked with the coronagraphic simulation pipeline presented in \citet{Boccaletti+2015}, which was used, for instance, to perform the modelling of the debris disk around HD\,106906 in \citet{Rouan+2025}.

\subsection{Modelling the two belts}
\label{section:model_2_belts}

Since both the inner and outer belts are modelled independently, we built a weighted combination to fit the models to the data.

The relative flux between the two components is determined using a least-squares minimization. The fit is performed within an elliptical aperture encompassing the whole disk, with a semi-major axis of $2.5\,''$ (major axis) and the same inclination and position angle as the disk. We exclude a patch of 2-pixel radius at y=-1.3\,\arcsec and x=0.77\,\arcsec from the star to avoid bad pixels corresponding to a poor correction (Appendix \ref{fig:mask_noasymmetry}). 

In total, we produced 252$\times$1568 models, corresponding to all the combinations of the inner belt and outer belt models. The best-fit model is defined as the one that minimizes the $\chi^2$ defined in Eq.\ref{eq:chi2}, and the likelihood $\mathrm{exp}(-\chi^2)/2$ is used to derive the posterior distributions. 

\begin{equation}
    \chi^2 = \sum_{i,j} \frac{\mathrm{(D_{ij}-\alpha.M_{ij})}^2}{\sigma_{ij}^2}, 
    \label{eq:chi2}
\end{equation}

\noindent where $\mathrm{D}$ are the data, $\mathrm{M}$ the model and $\sigma$ the map of uncertainties. $\alpha$ is a scaling factor calculated for each model which minimizes the quadratic difference between the image and the model due to the mass, which is arbitrarily fixed to 1 M$_\oplus$.
Instead of using the errors provided by the \texttt{JWST} pipeline, we estimate $\sigma$ from the azimuthal standard deviation in the image, which better accounts for the noise contribution from the various structures in the disk. The best-fit models are shown in Fig. \ref{fig:best_models} and the posterior distributions are presented in Appendix \ref{fig:posterior_nomask_asymmetry}. The derived disk parameters are summarized in Tab. \ref{tab:best_params}.

Estimating the disk flux requires first accounting for the attenuation induced by the coronagraph, which depends on the disk morphology, hence varies for each model in the grid and is different for the two belts. It is calculated as the flux ratio between the non-coronagraphic and the coronagraphic images for each belt, integrated over the photometric aperture defined above.
We considered two approaches: one using the actual image ($D_{ij}$), and one using simulated images ($\alpha.M_{ij}$). Those flux values are corrected by the attenuation to provide the actual disk flux. Both the transmission and the resulting fluxes are presented in Tab. \ref{tab:best_params}.

\begin{table}
    \centering
    \caption{The stellar properties used as input in \texttt{pyGrater}.}
    \begin{tabular}{c c c}
        \hline 
        \hline \\ [-1.5 ex]
        Stellar parameters  & Values & References\\ 
        \hline  \\ [-1.5 ex]
        Distance [pc] & 47.72 & 1 \\
        Temperature [K] & 6500 & 2\\
        Radius [R$_{\odot}$] & 1.32 & 2\\
        Mass [M$_{\odot}$] & 1.36 & 2\\
        log(g) [CGS] & 4.3 & 2\\
        Apparent magnitude (V) & 7.04 & 3\\
         \hline 
    \end{tabular}
    \tablefoot{[1]\cite{Gaia+2021}, [2] \cite{Reggiani+2024}, [3] \cite{Hog+2000}}
    \label{tab:stellar_params}
\end{table}

\begin{table}
    \centering
    \caption{List of parameter values we used to build the grid of models for both inner and outer belts. An intermediate belt is also assumed.}
    \begin{tabular}{c c c c}
        \hline 
        \hline \\ [-1.5 ex]
        Parameters  & Outer belt & Inner belt  & Mid belt \\ 
        \hline  \\ [-1.5 ex]
        $r_c$  [au] & [80 - 95] & [20 - 50]  & 47, 52 \\
        
        \ain & [4 - 10]  & [1 - 6] & 4, 10  \\
        \aout & [-1 - -8] & [-1 - -8] & -4, -10 \\
        a$_{min}$ [$\mu$m] & [0.1 - 1.5] & 0.1 & [0.1 - 1.5] \\
         \hline 
    \end{tabular}
    \label{tab:params}
\end{table}

\begin{table}
    \centering
    \caption{Best-fit parameters obtained from the $\chi^2$ minimization for the inner and outer belts.}
    \begin{tabular}{@{\extracolsep{5pt}}cccc@{}} 
        \hline 
        \hline \\ [-1.5 ex]
        \\ [-1.5 ex]
        Parameters & Inner belt & Outer belt \\ 
        \hline \\ [-1.5 ex]
        $r_c$  [au] & 37.5 & 87.5 \\
        \ain & 1 & 8 \\
        \aout & -4 & -5 \\
        a$_{min}$ [$\mu$m] & 0.1 & 1.0 \\
        \hline \\ [-1.5 ex]
        Transmission & 0.34 & 0.80 \\
        Absolute flux [mJy] & 3.7 & 3.4 \\
        \hline \\ [-1.5 ex]
        $\chi^2$ & 1.4 & - \\
        \hline
    \end{tabular}
    \tablefoot{The absolute flux of the disk and the transmission through the coronagraph are also reported. The $\chi^2$ value corresponds to the best-fit model.}
    \label{tab:best_params}
\end{table}

\section{Discussion}
\label{Sect:Discussion}
\subsection{Disk parameters}
\label{section:disk_params}
As shown in Tab. \ref{tab:best_params} and in the posterior distributions (Fig. \ref{fig:posterior_nomask_asymmetry}), the best-fit model for the outer belt indicates a characteristic radius {between 87.5 and $90$\,au}. The large value of the inner slope (\ain={8}) indicates a sharp inner edge. These results are in good agreement with previous scattered-light observations \citep{Stark+2014, Milli+2024}.
The outer slope is relatively steep (\aout={-5}) compared to what is measured in scattered-light ($\sim$-2.5, \citealp{Milli+2024, Thebault+2023}). In submillimeter observations, \cite{Marino+2016}  also measured a steeper radial profile than in scattered light. Indeed, as we are sensitive to different grain populations, the radial profile can vary from the scattered light to the thermal-emission regimes. At mid-IR wavelengths, \cite{Thebault+2023} showed that small grains dominate the thermal emission because they are hotter than larger grains, as shown in Fig. \ref{fig:TvsAmin}. Since these small grains are affected by the radiation pressure, they can extend outside the belt and contribute to the thermal emission. Bound larger grains, on the other hand, remain more confined to the belt and contribute to the emission close to the characteristic radius. Therefore, our measured outer slope appears to be consistent with this expectation.
The best-fit model obtained by the $\chi^2$ minimisation favours a minimum grain size of 1\,$\mu$m in the outer belt, which is consistent with measurements in recent works \citep{Xie+2025, Engler+2025}. These micron-sized grains are required to reproduce the brightness asymmetry of the outer belt due to forward scattering.

For the inner belt, the parameters should be interpreted with caution because its emission is affected by the diffraction pattern. Yet, we can derive generic conclusions: the inner belt has a radius of about $\sim$ {37.5}\,au, and features relatively shallow inner and outer slopes {(\ain\ $=1$, \aout\ $=-4$)}, indicating a broad distribution of dust extending inward from the belt. This suggests the presence of dust grains in the inner regions of the system, which had not been detected previously. Although the posterior distribution of $\alpha_{in}$  is strongly peaked around the best-fit values (Fig. \ref{fig:posterior_nomask_asymmetry}), this should not be interpreted as evidence that the inner slope is well constrained. Indeed, the coronagraphic simulations presented in Appendix \ref{appendix:panel_radius_alphain} reveal a degeneracy between the inner slope and the characteristic radius of the belt. They also show that an increase of the inner slope leads to a decrease in the flux.  At the same time, the morphology of models with steeper inner slopes becomes inconsistent with the observations for radii larger than 30\,au. The observed flux also depends on the belt radius through the coronagraphic transmission: changing the radius modifies the fraction of the emission attenuated by the coronagraph. Consequently, variations in the radius can be partly compensated for by adjusting the flux scaling factor during the $\chi^2$ minimization, leading to similar $\chi^2$ values for different combinations of parameters. Therefore, although the characteristic radius is around 37.5\,au, its precise value remains degenerate with the inner slope and the flux scaling factor. Finally, we note that extending the grid toward shallower inner and outer slopes has no physical ground ($\alpha_{in} > 0$ and $\alpha_{out} < 0$, \citealp{Augereau+1999}).

The forward modelling, together with the correction for the coronagraph attenuation (Sect.~\ref{section:model_2_belts}), provides an estimate of the intrinsic flux of each belt, from which we derive their dust masses. For the outer belt, we derive an {integrated} intrinsic flux of approximately 3.4\,mJy, corresponding to a dust mass of 1.3\,M$_\oplus$. For the inner belt, we derive a total flux of approximately 3.7\,mJy. {At this separation ($\sim$ 0.5\,\arcsec), its surface brightness is around 0.14\,mJy/\arcsec$^2$. By comparison, the surface brightness reported in Gemini/T-ReCS observations is around 3\,mJy/\arcsec$^2$ at the same separation (see Fig. 3 of \citealp{Chen+2008}). The emission measured from the inner belt is therefore significantly fainter than that measured in the T-ReCS observations, arguing in favor of a non-detection due to a higher central residual in the latter case.} Despite its flux being comparable to that of the outer belt, its dust mass is much lower, about $0.002$\,M$_{\oplus}$, owing to its higher dust temperature. {However, the mass is strongly dependent on the grain composition. In our study, we use astronomical silicates, which is a simplification, given the complex structure reported in \cite{Xie+2025}. In Appendix \ref{appendix:composition_mass} we discuss the effect of the grain composition on the mass.}

We estimate the uncertainty associated with our disk model by measuring the integrated flux within the asymmetry region in both the residual image and the reduced science image (Fig. \ref{fig:best_models}). We find this error is around 37\%. By comparison, the flux loss due to oversubtraction during the RDI process (see Sect.\ref{Sect: Data}) is estimated to be about 5\%, and is therefore significantly smaller than the model uncertainty. Applying a throughput correction to account for this oversubtraction would not significantly affect our results.

\subsection{Asymmetry of the outer belt}
The origin of the asymmetry observed in the outer belt is strongly related to the minimum grain size value. As shown in Fig. \ref{fig:ratio_scat_therm}, the ratio between the thermal emission and the scattered light varies significantly with the minimum grain size of the distribution. In particular, beyond 1\,$\mu$m, the scattered light becomes non negligible and produces a peak of forward scattering given the disk inclination.
Yet, the determination of the minimum grain size remains uncertain as explained in Sect. \ref{section:thermal_emission_disk_model}.

Therefore, we have considered two scenarios to explain the origin of the asymmetry. In the first scenario, we assume that the minimum grain size is a$_{min}$ = 1\,$\mu$m, which is the one favoured by our free parameter exploration (see Sect. \ref{section:thermal_emission_disk_model}). In this case, we show that most of the brightness enhancement is produced by forward scattering. The residual map (Fig.~\ref{fig:best_models}) shows that a significant part of the asymmetry observed in the data is reproduced by the model and therefore could be consistent with a forward-scattering effect. However, a residual emission of a few $\mu$Jy remains at around 310\deg (PA is North to East). This residual could indicate that the asymmetry may not be explained only with forward scattering. Instead, this additional emission could also be the result of an enhancement of dust density. This assumption was already proposed by \cite{Chen+2008}, who also identified this asymmetry in Gemini South T-ReCS data from July 2006 at 18.3$\muup$m, a wavelength at which scattering should be negligible {(F$_{sca}$/F$_{th}$ = 0.0033, for a$_{min}$=1\,$\mu$m)}.

We also consider an alternative scenario, in which we assume a$_{min}$ = 0.1 $\mu$m, as needed by \cite{Milli+2024} to reproduce scattered light observations. At 11.4\,$\mu$m, for 0.1 $\mu$m grain sizes, the scattering component becomes much smaller than the thermal emission (Fig. \ref{fig:ratio_scat_therm}), so that the asymmetry cannot be the effect of forward scattering. We perform the minimization again as presented in Sect. \ref{section:model_2_belts}, fixing the minimum grain size $a_{min}$ of the outer belt to 0.1 $\mu$m. In that case, the asymmetry is masked out (Fig. \ref{fig:mask_asymmetry}) and not included in the fit. The results of this fitting are presented in Appendix \ref{appendix:case_asymmetry}. The morphology of the outer belt is unchanged (Tab. \ref{tab_app:best_params_case2}), except for the outer slope, which becomes \aout=-2, smoother than in the first fit, which was -5. This difference is expected because the grain smaller than the blowout size included in this model leads to a shallower radial profile in the outer regions (see \citealp{Thebault+2023}). The resulting radial distribution is therefore more extended, and is more consistent with the scattered-light observations of \citet{Milli+2024} and \citet{Stark+2014}.

\noindent
In this scenario, the residual map (Fig. \ref{fig:mask_asymmetry}, right) shows that the azimuthal asymmetry is not reproduced by the model when assuming an azimuthally uniform dust density. The brightness enhancement must therefore be explained with a local increase of dust density or a  {local} change of a$_{min}$. As highlighted in Sect. $\ref{section:thermal_emission_disk_model}$, the presence of a significant population of submicron grains is expected for bright (i.e., highly collisionally active) debris disks. \cite{Thebault+2019} have shown that the contribution of unbound grains to the thermal emission becomes non-negligible for systems with fractional IR luminosity larger than 0.1\% (see Fig. 4 of that paper), which is the case here (f$_d$=0.2\%). In this small a$_{min}$ scenario, the observed brightness enhancement cannot be explained by scattering and has to correspond to a physical overdensity of material, which could for instance be the result of the recent breakup of a large object \citep{Kral+2015}. Note, however, that, even if a$\leq$a$_{blowout}$ grains are present,  their number should be lower than the one derived here by assuming a constant power-law for the size distribution extending down to 0.1 $\mu$m (because there is an unavoidable discontinuity at the a=a$_{blowout}$ transition, see \citealp{Thebault+2019}), so that the conclusions of this second scenario should be taken with caution.
{In addition, the ALMA 1.3\,mm observations of \cite{Marino+2016} are consistent with an axisymmetric ring and show no counterpart to this asymmetry. However, this non-detection does not rule out a local dust overdensity, since ALMA traces larger grains, whereas the asymmetry would be due to sub-micron grains. A similar situation is observed in the $\beta$ Pic planetary system, where both a clump and a "cat's tail" have been observed in the mid-IR but are not detected at 1.3\,mm in the dust continuum \citep{Telesco+2005, Rebollido+2024, Matra+2019}. Several scenarios have been proposed to explain these structures, two of which could also be relevant to HD 181327. First, dust could be trapped in resonance by an outward-migrating planet \citep{Wyatt+2003}. In this case, grains larger than a critical size, which depends on the planet mass and the stellar properties, follow the clumpy distribution of the resonant planetesimals, and the smallest grains (typically smaller than a few $\mu$m) produced by their destruction are asymmetric as well, while intermediate-sized grains are no longer in resonance and are axisymmetric \citep{Wyatt+2006}. Therefore, the asymmetry is expected to be stronger for sub-blowout grains than millimetre-sized grains \citep{Wyatt+2006, Matra+2019}.
Second, a recent giant collision could have produced a population of grains dominated by sub-blowout-size grains \citep{Kral+2015, Jackson+2014}. Millimetre-sized grains would be expected to remain more closely associated with the parent-body population near the collision site. Detecting them would therefore require probing the belt at higher angular resolution with ALMA to detect this collision site, known as the "pinch point". However, the characterisation of this effect is beyond the scope of the paper. To conclude, in both scenarios,  an asymmetry dominated by small grains could therefore remain undetected in the ALMA observations.}

These two scenarios indicate a degeneracy between the minimum grain size and the origin of the outer-belt asymmetry. If $a_{\min}$=1 $\mu$m, the observed brightness enhancement can be largely explained by forward scattering, whereas if $a_{\min}=0.1~\mu$m, the scattered-light contribution is too weak compared to thermal emission and the asymmetry must instead be explained by a local dust density enhancement. Given the observations and the different minimum grain sizes derived in previous studies, we cannot firmly conclude about the origin of the asymmetry.

\subsection{Asymmetry of the inner belt}
\label{section:inner_asymm}

As shown in the residual map (right panel of Fig. \ref{fig:best_models}) the inner belt is also not uniform but features an asymmetry, nearly point-like, located at the south.
Since the image of this inner belt is essentially a diffraction pattern ($\sim$1.3 $\lambda$/D), meaning that it is not fully spatially resolved, it is more difficult to analyse compared to the outer belt. Here, we assume three scenarios: a pointing offset due to a failure of the Target Acquisition procedure, a residual caused by the use of a single dither of the reference star during the subtraction of the stellar diffraction (Sect. \ref{Sect: Data}) or an actual point source located within or close to the belt. 

To test the first scenario, we generated a grid of coronagraphic images with various offsets ranging between 0 and 2 pixels (i.e., between 0 and 220 mas), with steps of 0.1 pixels. We find that, under this hypothesis, the pointing offset would be
larger than 1 pixel (0.9 pixel in x direction and 1.0 in the y direction in the detector plane), so $\sim$110\, mas. This is significantly larger than the pointing accuracy of JWST after target acquisition, which is usually in the range of a few mas. With such an amplitude, the offset would be easily visible in the raw data (before the subtraction of the reference star) which is not the case (see Fig. \ref{fig:raw_data}). Therefore, we can safely reject this hypothesis.

Secondly, the asymmetry could be introduced in the process of the reference star subtraction.
As described in Sect. \ref{Sect: Data}, we used the best dither among the nine positions of the reference star small grid dither. A small mismatch in the centering between the science target and the reference could produce such residuals. To test this scenario, we simulated with \texttt{STPSF} the subtraction of two
coronagraphic images with a small offset of a few milliarcseconds. We generated a grid of coronagraphic images with offsets ranging from 1 to 4 mas in the negative x direction and from 0.5 to 4 mas in the negative y direction. Each simulated coronagraphic image was subtracted from the simulation corresponding to the best dither used in the data reduction. We then used a $\chi^2$ minimisation to identify the offset reproducing the best match to the observed asymmetry. We find that an offset of 2 mas (0.02 pixels) in the negative x direction and 3 mas (0.03 pixels) in the negative y direction reproduces an asymmetric feature with a similar intensity as in the data, with a peak brightness of $\sim$2 MJy/sr.
The comparison between the asymmetry and the simulation is shown in Fig. \ref{appendix:simu_dither}. Although this test is qualitative, it shows that a small mismatch between the reference star and the target, smaller than the dither offsets used in the small-grid dither, could reproduce the observed asymmetry and therefore cannot be ruled out.

\begin{figure}
    \centering
    \resizebox{\hsize}{!}{\includegraphics{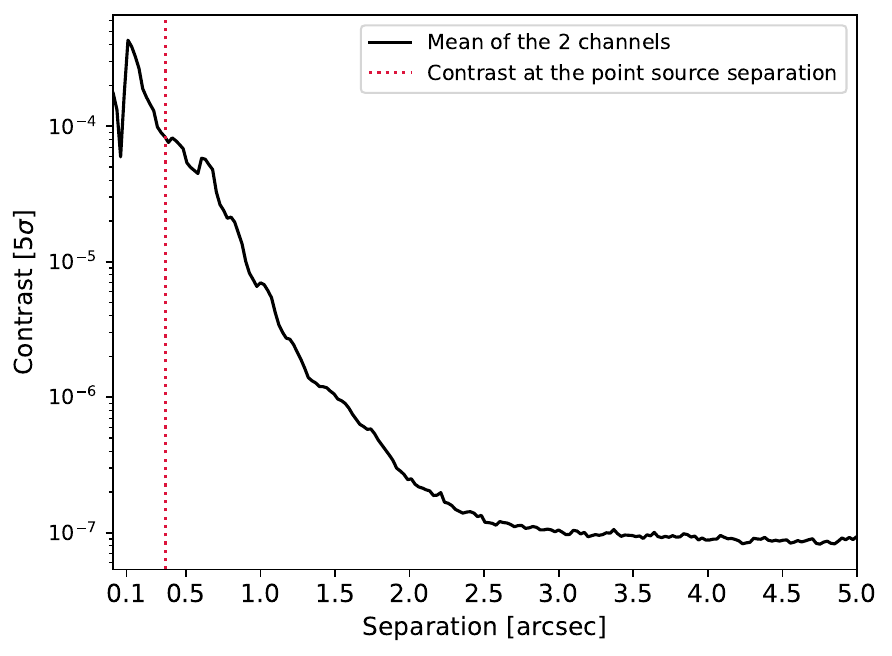}}    \caption{Detection limit of the 2023 VLT/SPHERE data from the HCDC. The contrast curve is calculated to 5$\sigma$ and represented by the solid black line. The dotted red line indicates the separation of the observed point source discussed in Sect. \ref{section:inner_asymm}.}
    \label{fig:contrast_curve_sphere}
\end{figure}

Finally, assuming the asymmetry in the inner belt is due to a point source (labeled s1 in Fig. \ref{appendix:sources}), we extract its photometry in the residual image once the best disk model is subtracted (Fig. \ref{fig:best_models}, right), using both aperture photometry and fake source injection. 
Again, the attenuation by the coronagraph must be accounted for, but more importantly, the nonlinearity intrinsic to the 4QPM affects the morphology of the source image. For this reason, we tested three different aperture locations. With the fake source injection, the best minimization is obtained for an initial position of [-0.5,-3.5] pixels with respect to the star, leading to an optimal location of $\Delta RA = 0.016''$, $\Delta\delta = -0.506''$. The residuals are shown in Fig. \ref{appendix:s1_residuals}. At this separation, the throughput of the coronagraph is only 33\%, illustrating the capacity of the MIRI coronagraph to go beyond the classical definition of the inner working angle.  We measured a flux of $97\pm13$\,$\mu$Jy, corresponding to $2.29\pm0.31  \times10^{-18}$ W/m$^2$/$\muup$m. This flux may correspond to the emission of a planetary-mass object with a temperature of about 900-1000\,K, if we assume a radius of 1.3 R$_{\mathrm{Jupiter}}$ \citep{Charnay+2018}. Using the \texttt{HADES}  model grid \citep{Wilkinson+2024, Wilkinson+2026} this temperature and flux correspond to a mass of $\sim$4 M$_J$.
In addition, we check whether such a companion should be detected in VLT/SPHERE observations. We retrieved public data from the HCDC\footnote{\url{https://hc-dc.cnrs.fr/}} {(High Contrast Data Centre, \citealp{Delorme+2017})} obtained in 2023, which are reduced using cADI {(Classical Angular Differential Imaging, \citealp{Marois+2006})} method. The resulting contrast curves are shown in Fig.~\ref{fig:contrast_curve_sphere}. The red line indicates the contrast limit at the location of the candidate point source. The contrast at this separation is approximately $8.5\times10^{-5}$, corresponding to a flux of $\sim10$ $\mu$Jy. Using the \texttt{HADES} and \texttt{BT-Settl} models \citep{Allard+2014}, we estimate a corresponding detection limit of approximately 3 - 4 M$_J$ for SPHERE. The mass derived from the MIRI photometry is close to the SPHERE detection limit. The non detection in the SPHERE data does not exclude the point source scenario, but we have no evidence for the presence of a planetary companion.

\subsection{A third ring ?}
\label{section:third_ring}
As mentioned in Sect. \ref{Sect: Data}, an intermediate (because located between the outer and the inner ring), third ring component is detected in the data, which can be attributed to a diffraction pattern (the equivalent of the first Airy ring) associated with the inner disk, as supported by the two-belt modelling (see Fig. \ref{fig:best_models}). Yet, we cannot fully exclude an actual disk component, especially since the morphology of this feature is visually more circular than a diffraction pattern. Therefore, we investigated the presence of an intermediate belt. To limit the computational cost, we did not explore the whole parameter space for a 3-belt model.
Instead, we adopted two complementary approaches. First, we fixed the geometry of the inner and outer belts to their best-fit values (Tab.~\ref{tab:best_params}) and added a third belt to this model. The parameter range explored for this additional component is summarized in the third column of Tab. \ref{tab:params}. Then, a new least-squares minimization is performed, allowing the relative fluxes of the three components to vary. In the second approach, the geometry of the three belts is allowed to vary, while the parameter space of the intermediate belt is reduced to $r_c=[37, 42, 47, 52]$ au, $\alpha_{in} = 10$ and $\alpha_{out}$=-10. The least-squares minimization is then repeated to determine the relative contribution of each belt. However, in both approaches, the intermediate component remains poorly constrained and is assigned a negligible flux contribution. At this point, we find no significant evidence for the presence of a third belt. Additional observations at different wavelengths will be necessary to distinguish between an intrinsic disk component and a diffraction artifact associated with the inner belt. If the feature originates from diffraction, its separation from the star should scale linearly with the wavelength, as expected for an Airy-like pattern, whereas a physical belt should remain at a fixed location regardless of wavelength.

\subsection{Detection limits}

Several sources are identified in the field in addition to S1 (Fig. \ref{appendix:sources}) labelled S2 to S10. Several of those sources are detected in past observations, such as S2, S4, S5 and S8 with HST \citep{Schneider+2006, Schneider+2014} and SPHERE \citep{Milli+2024}. Other sources are not detected or are out of the field-of-view of these instruments, but none of them are likely 
to be planetary companions and are probably stars or background galaxies. In Tab. \ref{tab:bgdsources} we provide the positions and fluxes of all sources in the field that are retrieved by aperture photometry and negative source injection, taking into account the attenuation by the coronagraph.

\begin{figure}
    \centering
    \resizebox{\hsize}{!}{\includegraphics{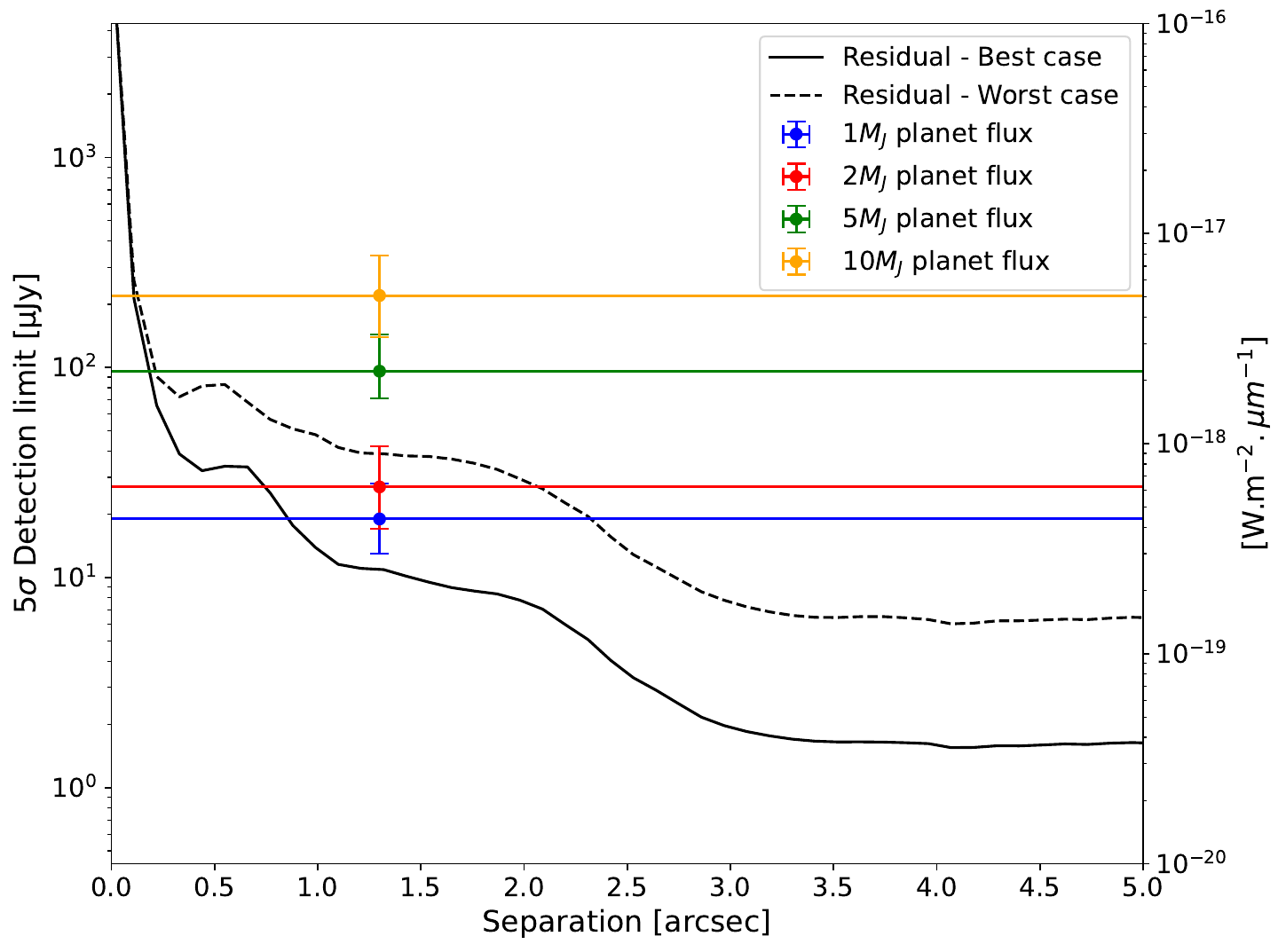}}
    \caption{$5\sigma$ detection limit in $\mu$Jy for roll 2 with the disk subtracted by the best model, in the most favourable case (full black line) and the worst case (dashed black line). The most favourable case corresponds to diagonal axes relative to the 4QPM's junctions (highest transmission), while the worst case is aligned on the 4QPM's junction (lowest transmission). Colored lines correspond to the expected fluxes for a planet with a mass of 1 (blue), 2 (red), 5 (green) and 10\,$M_J$ (yellow). Points associated with the colors correspond to the expected flux for a planet at 62\,au.}
    \label{fig:lim_det}
\end{figure}

The detection limit in $\mu$Jy is obtained by computing the radial profile (standard deviation) from the center to the edge of the image with a step of 1 pixel. The standard deviation is computed in a ring with a width of 3$\lambda/D$ and a radius equal to the distance between the center and the current pixel step. Background objects are masked. As we measure the flux of sources in an aperture of 3$\lambda/D$ of diameter, we applied an aperture correction factor (2.09, the ratio measured with \texttt{STPSF} between the full PSF and the PSF seen through the aperture) and a correction factor of the square root of the number of pixels in the aperture ($\sim$76 pixels). Finally, the radial profile is multiplied by the coronagraph transmission, which is computed at each pixel with \texttt{STPSF}. We produced two detection limits, one in the optimal case along the coronagraph's diagonal, as far as possible from the 4QPM transitions, the other one in the less optimal case, along of the 4QPM transitions. The Figure \ref{fig:lim_det} shows the detection limit in $\mu$Jy for roll 2, subtracted by the best model of the disk, in the best and worst case of transmission.

\citealp{fox+2025} reported that a $2-5\,M_{J}$ planet located at $\sim$62\,au could be the possible cause of the asymmetry revealed by \cite{Stark+2014} in the northwestern part of the outer belt, based on a dynamical analysis. Using the detection limit curve at 11.4\,$\mu$m (Fig. \ref{fig:lim_det}) we compute the expected flux for a $18.5^{+2}_{-2.4}\,$ Myr old planet of 1, 2, 5 and 10\,$M_J$ at 62\,au, assuming a metallicity of log(Z/Z$_{\odot}) = 0\pm0.5$ using the code \texttt{exoweave\footnote{\url{https://github.com/ChristianSWilkinson/exoweave}}} \citep{Wilkinson+2024}  and \texttt{CoolTrack}\footnote{\url{https://github.com/ChristianSWilkinson/cooltrack}} \cite{Wilkinson+2026}. Results are summarized in Tab. \ref{tab:planet_lim} and compared to similar results obtained with \texttt{ATMO} \citep{phillips+2020}. According to our detection limit after the disk subtraction, a planet with a mass of 2 to 5\,M$_J$ should have been detected at 62\,au, given that the asymmetry is located at about 45\,$\degb$ from the 4QPM transitions.

\begin{table}
    \centering
    \caption{Expected flux for a planet of 1, 2, 5 or 10\,$M_J$ at 62.5$\pm$1.5 au with \texttt{HADES}/\texttt{CoolTrack} (columns 2 and 3), and with \texttt{ATMO} (column 4, for comparison).}
    \begin{tabular}{cccc}
        \hline
        Planet mass  & Flux HADES & Flux Error (+/-) & Flux ATMO\\ 
         $[M_J]$ & [$\mu$Jy] & [$\mu$Jy] & [$\mu$Jy] \\ \hline 
        1 & 19 & 9.0/6.0 & 21.8\\ 
        2 & 26 & 15/10 & 43.6\\ 
        5 & 94 & 48/25 & 101\\ 
        10 & 220 & 120/80 & 193\\ \hline
    \end{tabular}
    \label{tab:planet_lim}
\end{table}

\section{Conclusions}
\label{Sect:Conclusions}

In this paper, we present the results of the MIRI coronagraphic observations at 11.4\,$\mu$m of the debris disk around the star HD 181327. 
We summarize below the main findings:
\begin{itemize}
    \item 
    MIRI's coronagraph allowed us to discover a new inner dust population at distances {closer than 37\,au} in addition 
    to the formerly known debris belt at 87.5\,au.
    \item To interpret the data, we developed a pipeline combining the disk emission (\texttt{pyGrater}) and a coronagraphic simulator (\texttt{STPSF}). We built a library of pre-computed coronagraphic images spanning a grid of 200$\times$200 pixels oversampled by a factor of 2 with respect to MIRI's pixel. This dataset can be used as input for the analysis of any other systems.
    \item The best-fit model is obtained with a $\chi^2$ minimisation on a grid of more than 1 million models. We found results in agreement with previous studies for the outer belt with a radius of around 87.5\,au and a sharp inner edge. The outer edge is steeper than at short wavelengths due to the exponential dependence of the grain's emission on temperature.
    \item  The parameters of the inner belt are not well constrained because its image is strongly impacted by the diffraction given the angular resolution achieved with MIRI.
    In particular, the characteristic radius is degenerate with the flux of the belt, because of the non linear behaviour of the coronagraph with the angular size of the belt.
    The characteristic radius of $\sim$37.5\,au should be regarded as an upper limit rather than the precise size of the belt.
    \item The outer belt shows a northeastern asymmetry whose origin can be interpreted in two different ways. If the minimum grain size is determined by the blowout size, so about 1\,$\mu$m, then the asymmetry can be mostly explained by forward scattering. On the contrary, if sub-micron grains are present, their thermal emission strongly dominates over scattered light, and the asymmetry would necessarily be related to a local dust density enhancement. We note that in the first scenario, the modelling does not entirely reproduce the brightness of the forward scattering peak, so part of the northeastern asymmetry could also be related to a density variation in the belt.
    \item {This overdensity, which was also suggested by \citet{Chen+2008} but was not detected in the ALMA observations, could arise from at least two different scenarios, in comparison to the $\beta$ Pictoris disk. Small dust grains could either be trapped in resonance with an outward-migrating planet or be produced by a recent giant collision. Distinguishing between these scenarios will require new observations with MIRI/MRS or higher-angular-resolution observations with ALMA.}
    \item Another asymmetry is detected close to the star ($\sim$0.4\,\arcsec) which is likely due to an offset of only a few milliarcsec between the target and the reference star, illustrating the excellent capacity of the JWST target acquisition procedure. Although less robust, the scenario of a point source is also discussed.
    \item We discussed the presence of a third ring between the inner and outer belts, or a feature associated with the diffraction pattern of the inner belt. New observations at another wavelength will help distinguish between these two scenarios. 
    \item  We excluded the presence of a 2-5\,M$_J$ planet at $\sim$62\,au as a possible interpretation of the ring-like morphology of the disk.
\end{itemize}

\begin{acknowledgement}
The authors would like to thank the referee for their constructive comments, which helped improve the clarity and robustness of this paper. M.C. acknowledges the Centre National d’Études Spatiales (CNES, Toulouse, France) for supporting the Ph.D. fellowship. This project has received funding from the European Research Council (ERC) under the European Union’s Horizon 2020 research and innovation programme (COBREX; grant agreement no. 885593; EPIC, grant agreement no. 819155). This work has made use of the High Contrast Data Centre, jointly operated by OSUG/IPAG (Grenoble), PYTHEAS/LAM/CeSAM (Marseille), OCA/Lagrange (Nice), Observatoire de Paris/LESIA (Paris), and Observatoire de Lyon/CRAL, and supported by a grant from Labex OSUG2020 (Investissements d’avenir – ANR10 LABX56). JM acknowledges funding from the Agence Nationale de la Recherche through the DDISK project (grant No. ANR-21-CE31-0015) and from the ‘Programme National de Planétologie’ (PNP) of CNRS-INSU in France through the EPOPEE project (Etude des POussières Planétaires Et Exoplanétaires). The authors thank C.Stark for providing reduced HST/STIS data.
\end{acknowledgement}

\bibliographystyle{aa}
\bibliography{references}

@ARTICLE{Augereau+1999,
       author = {{Augereau}, J.~C. and {Lagrange}, A.~M. and {Mouillet}, D. and {Papaloizou}, J.~C.~B. and {Grorod}, P.~A.},
        title = "{On the HR 4796 A circumstellar disk}",
      journal = {\aap},
         year = 1999,
        month = aug,
       volume = {348},
        pages = {557-569},
          doi = {10.48550/arXiv.astro-ph/9906429},
archivePrefix = {arXiv},
       eprint = {astro-ph/9906429},
 primaryClass = {astro-ph},
       adsurl = {https://ui.adsabs.harvard.edu/abs/1999A&A...348..557A}
}

@article{Rouan+2000,
  title = {The {{Four}}-{{Quadrant Phase}}-{{Mask Coronagraph}}. {{I}}. {{Principle}}},
  author = {Rouan, D. and Riaud, P. and Boccaletti, A. and Cl{\'e}net, Y. and Labeyrie, A.},
  year = 2000,
  month = nov,
  journal = {PASP},
  volume = {112},
  number = {777},
  pages = {1479--1486},
  issn = {0004-6280, 1538-3873},
  doi = {10.1086/317707},
  urldate = {2025-10-06},
  langid = {english}
}

@inproceedings{Perrin+2014,
  title = {Updated Point Spread Function Simulations for {{JWST}} with {{WebbPSF}}},
  booktitle = {{{SPIE Astronomical Telescopes}} + {{Instrumentation}}},
  author = {Perrin, Marshall D. and Sivaramakrishnan, Anand and Lajoie, Charles-Philippe and Elliott, Erin and Pueyo, Laurent and Ravindranath, Swara and Albert, Lo{\"i}c},
  editor = {Oschmann, Jacobus M. and Clampin, Mark and Fazio, Giovanni G. and MacEwen, Howard A.},
  year = 2014,
  month = aug,
  pages = {91433X},
  address = {Montr\'eal, Quebec, Canada},
  doi = {10.1117/12.2056689},
  urldate = {2025-10-22},
  langid = {english}
}

@article{Boccaletti+2015,
  title = {The {{Mid-Infrared Instrument}} for the {{{\emph{James Webb Space Telescope}}}} , {{V}}: {{Predicted Performance}} of the {{MIRI Coronagraphs}}},
  shorttitle = {The {{Mid-Infrared Instrument}} for the {{{\emph{James Webb Space Telescope}}}} , {{V}}},
  author = {Boccaletti, A. and Lagage, P.-O. and Baudoz, P. and Beichman, C. and Bouchet, P. and Cavarroc, C. and Dubreuil, D. and Glasse, Alistair and Glauser, A. M. and Hines, D. C. and Lajoie, C.-P. and Lebreton, J. and Perrin, M. D. and Pueyo, L. and Reess, J. M. and Rieke, G. H. and Ronayette, S. and Rouan, D. and Soummer, R. and Wright, G. S.},
  year = 2015,
  month = jul,
  journal = {PASP},
  volume = {127},
  number = {953},
  pages = {633--645},
  issn = {00046280, 15383873},
  doi = {10.1086/682256},
  urldate = {2025-10-06},
  langid = {english}
}

@article{Boccaletti+2022,
  title = {{{JWST}}/{{MIRI}} Coronagraphic Performances as Measured on-Sky},
  author = {Boccaletti, A. and Cossou, C. and Baudoz, P. and Lagage, P. O. and Dicken, D. and Glasse, A. and Hines, D. C. and Aguilar, J. and Detre, O. and Nickson, B. and {Noriega-Crespo}, A. and G{\'a}sp{\'a}r, A. and Labiano, A. and Stark, C. and Rouan, D. and Reess, J. M. and Wright, G. S. and Rieke, G. and Garcia Marin, M. and Lajoie, C. and Girard, J. and Perrin, M. and Soummer, R. and Pueyo, L.},
  year = 2022,
  month = nov,
  journal = {A\& A},
  volume = {667},
  pages = {A165},
  issn = {0004-6361, 1432-0746},
  doi = {10.1051/0004-6361/202244578},
  urldate = {2025-10-06},
  copyright = {https://creativecommons.org/licenses/by/4.0},
  langid = {english}
}

@article{Boccaletti+2024,
  title = {Imaging Detection of the Inner Dust Belt and the Four Exoplanets in the {{HR}} 8799 System with {{JWST}}'s {{MIRI}} Coronagraph},
  author = {Boccaletti, Anthony and M{\^a}lin, Mathilde and Baudoz, Pierre and Tremblin, Pascal and Perrot, Cl{\'e}ment and Rouan, Daniel and Lagage, Pierre-Olivier and Whiteford, Niall and Molli{\`e}re, Paul and Waters, Rens and Henning, Thomas and Decin, Leen and G{\"u}del, Manuel and Vandenbussche, Bart and Absil, Olivier and Argyriou, Ioannis and Bouwman, Jeroen and Cossou, Christophe and Coulais, Alain and Gastaud, Ren{\'e} and Glasse, Alistair and Glauser, Adrian M. and Kamp, Inga and Kendrew, Sarah and Krause, Oliver and Lahuis, Fred and Mueller, Michael and Olofsson, Goran and Patapis, Polychronis and Pye, John and Royer, Pierre and Serabyn, Eugene and Scheithauer, Silvia and Colina, Luis and Van Dishoeck, Ewine F. and Ostlin, G{\"o}ran and Ray, Tom P. and Wright, Gillian},
  year = 2024,
  month = jun,
  journal = {A\&A},
  volume = {686},
  pages = {A33},
  issn = {0004-6361, 1432-0746},
  doi = {10.1051/0004-6361/202347912},
  urldate = {2025-10-06},
  copyright = {https://creativecommons.org/licenses/by/4.0},
  langid = {english}
}

@article{Malin+2024,
  title = {Unveiling the {{HD}} 95086 System at Mid-Infrared Wavelengths with {{JWST}}/{{MIRI}}},
  author = {M{\^a}lin, Mathilde and Boccaletti, Anthony and Perrot, Cl{\'e}ment and Baudoz, Pierre and Rouan, Daniel and Lagage, Pierre-Olivier and Waters, Rens and G{\"u}del, Manuel and Henning, Thomas and Vandenbussche, Bart and Absil, Olivier and Barrado, David and Cossou, Christophe and Decin, Leen and Glauser, Adrian M. and Pye, John and Olofsson, Goran and Glasse, Alistair and Lahuis, Fred and Patapis, Polychronis and Royer, Pierre and Scheithauer, Silvia and Whiteford, Niall and Serabyn, Eugene and Choquet, Elodie and Colina, Luis and Ostlin, G{\"o}ran and Ray, Tom P. and Wright, Gillian},
  year = 2024,
  month = oct,
  journal = {A\&A},
  volume = {690},
  pages = {A316},
  issn = {0004-6361, 1432-0746},
  doi = {10.1051/0004-6361/202450470},
  urldate = {2025-10-06},
  copyright = {https://creativecommons.org/licenses/by/4.0},
  langid = {english}
}

@article{Malin+2025,
  title = {First Unambiguous Detection of Ammonia in the Atmosphere of a Planetary Mass Companion with {{JWST}}/{{MIRI}} Coronagraphs},
  author = {M{\^a}lin, Mathilde and Boccaletti, Anthony and Perrot, Cl{\'e}ment and Baudoz, Pierre and Rouan, Daniel and Lagage, Pierre-Olivier and Waters, Rens and G{\"u}del, Manuel and Henning, Thomas and Vandenbussche, Bart and Absil, Olivier and Barrado, David and Charnay, Benjamin and Choquet, Elodie and Cossou, Christophe and Danielski, Camilla and Decin, Leen and Glauser, Adrian M. and Pye, John and Olofsson, Goran and Glasse, Alistair and Patapis, Polychronis and Royer, Pierre and Scheithauer, Silvia and Serabyn, Eugene and Tremblin, Pascal and Whiteford, Niall and Van Dishoeck, Ewine F. and Ostlin, G{\"o}ran and Ray, Tom P. and Wright, Gillian},
  year = 2025,
  month = jan,
  journal = {A\&A},
  volume = {693},
  pages = {A315},
  issn = {0004-6361, 1432-0746},
  doi = {10.1051/0004-6361/202452695},
  urldate = {2025-10-06},
  copyright = {https://creativecommons.org/licenses/by/4.0},
  langid = {english}
}

@article{Rouan+2025,
  title = {{{MIRI-JWST}} Mid-Infrared Direct Imaging of the Debris Disk of {{HD}} 106906: {{Structure}} and Mass of the Disk},
  shorttitle = {{{MIRI-JWST}} Mid-Infrared Direct Imaging of the Debris Disk of {{HD}} 106906},
  author = {Rouan, Daniel and Boccaletti, Anthony and Perrot, Cl{\'e}ment and Baudoz, Pierre and M{\^a}lin, Mathilde and Lagage, Pierre-Olivier and Waters, Rens and G{\"u}del, Manuel and Henning, Thomas and Vandenbussche, Bart and Absil, Olivier and Barrado, David and Cossou, Christophe and Decin, Leen and Glauser, Adrian M. and Pye, John and Patapis, Polychronis and Whiteford, Niall and Serabyn, Eugene and Choquet, Elodie and Ostlin, G{\"o}ran and Ray, Tom P. and Wright, Gillian},
  year = 2025,
  month = jun,
  journal = {A\&A},
  volume = {698},
  pages = {A113},
  issn = {0004-6361, 1432-0746},
  doi = {10.1051/0004-6361/202452302},
  urldate = {2025-10-06},
  copyright = {https://creativecommons.org/licenses/by/4.0},
  langid = {english}
}

@article{Chen+2008,
  title = {A {{Possible Icy Kuiper Belt}} around {{HD}} 181327},
  author = {Chen, Christine H. and Fitzgerald, Michael P. and Smith, Paul S.},
  year = 2008,
  month = dec,
  journal = {ApJ},
  volume = {689},
  number = {1},
  eprint = {0808.2273},
  primaryclass = {astro-ph},
  pages = {539--544},
  issn = {0004-637X, 1538-4357},
  doi = {10.1086/592567},
  urldate = {2026-03-04},
  archiveprefix = {arXiv}
}

@article{Hughes+2018,
  title = {Debris {{Disks}}: {{Structure}}, {{Composition}}, and {{Variability}}},
  shorttitle = {Debris {{Disks}}},
  author = {Hughes, A. Meredith and Duch{\^e}ne, Gaspard and Matthews, Brenda C.},
  year = 2018,
  month = sep,
  journal = {ARA\&A},
  volume = {56},
  number = {1},
  pages = {541--591},
  issn = {0066-4146, 1545-4282},
  doi = {10.1146/annurev-astro-081817-052035},
  urldate = {2026-03-02},
  langid = {english}
}

@article{Jackson+2014,
  title = {Debris Froms Giant Impacts between Planetary Embryos at Large Orbital Radii},
  author = {Jackson, Alan P. and Wyatt, Mark C. and Bonsor, Amy and Veras, Dimitri},
  year = 2014,
  month = jun,
  journal = {MNRAS},
  volume = {440},
  number = {4},
  pages = {3757--3777},
  issn = {1365-2966, 0035-8711},
  doi = {10.1093/mnras/stu476},
  urldate = {2026-03-11},
  langid = {english}
}

@article{Lebreton+2012,
  title = {An Icy {{Kuiper}} Belt around the Young Solar-Type Star {{HD}} 181327},
  author = {Lebreton, J. and Augereau, J.-C. and Thi, W.-F. and Roberge, A. and Donaldson, J. and Schneider, G. and Maddison, S. T. and M{\'e}nard, F. and {Riviere-Marichalar}, P. and Mathews, G. S. and Kamp, I. and Pinte, C. and Dent, W. R. F. and Barrado, D. and Duch{\^e}ne, G. and Gonzalez, J.-F. and Grady, C. A. and Meeus, G. and Pantin, E. and Williams, J. P. and Woitke, P.},
  year = 2012,
  month = mar,
  journal = {A\&A},
  volume = {539},
  pages = {A17},
  issn = {0004-6361, 1432-0746},
  doi = {10.1051/0004-6361/201117714},
  urldate = {2026-01-13},
  langid = {english}
}

@article{mamajek+2004,
  title = {Constraining the {{Lifetime}} of {{Circumstellar Disks}} in the {{Terrestrial Planet Zone}}: {{A Mid-IR Survey}} of the 30-{{Myr-old Tucana-Horologium Association}}},
  shorttitle = {Constraining the {{Lifetime}} of {{Circumstellar Disks}} in the {{Terrestrial Planet Zone}}},
  author = {Mamajek, Eric E. and Meyer, Michael R. and Hinz, Philip M. and Hoffmann, William F. and Cohen, Martin and Hora, Joseph L.},
  year = 2004,
  month = sep,
  journal = {ApJ},
  volume = {612},
  number = {1},
  eprint = {astro-ph/0405271},
  pages = {496--510},
  issn = {0004-637X, 1538-4357},
  doi = {10.1086/422550},
  urldate = {2026-03-12},
  archiveprefix = {arXiv}
}

@article{Marino+2016,
  title = {Exocometary Gas in the {{HD}} 181327 Debris Ring},
  author = {Marino, S. and Matr{\`a}, L. and Stark, C. and Wyatt, M. C. and Casassus, S. and Kennedy, G. and Rodriguez, D. and Zuckerman, B. and Perez, S. and Dent, W. R. F. and Kuchner, M. and Hughes, A. M. and Schneider, G. and Steele, A. and Roberge, A. and Donaldson, J. and Nesvold, E.},
  year = 2016,
  month = aug,
  journal = {MNRAS},
  volume = {460},
  number = {3},
  pages = {2933--2944},
  issn = {0035-8711, 1365-2966},
  doi = {10.1093/mnras/stw1216},
  urldate = {2026-01-19},
  langid = {english}
}

@article{Milli+2024,
  title = {The Polarisation Properties of the {{HD}} 181327 Debris Ring: {{Evidence}} for Sub-Micron Particles from Scattered Light Observations},
  shorttitle = {The Polarisation Properties of the {{HD}} 181327 Debris Ring},
  author = {Milli, J. and Choquet, E. and Tazaki, R. and M{\'e}nard, F. and Augereau, J.-C. and Olofsson, J. and Th{\'e}bault, P. and Poch, O. and {Levasseur-Regourd}, A.-C. and Lasue, J. and Renard, J. B. and Hadamcik, E. and Baruteau, C. and Schmid, H. M. and Engler, N. and Van Holstein, R. G. and Zubko, E. and Lagrange, A. M. and Marino, S. and Pinte, C. and Dominik, C. and Boccaletti, A. and Langlois, M. and Zurlo, A. and Desgrange, C. and Gluck, L. and Mouillet, D. and Costille, A. and Sauvage, J. F.},
  year = 2024,
  month = mar,
  journal = {A\&A},
  volume = {683},
  pages = {A22},
  issn = {0004-6361, 1432-0746},
  doi = {10.1051/0004-6361/202347933},
  urldate = {2026-01-09},
  copyright = {https://creativecommons.org/licenses/by/4.0},
  langid = {english}
}

@article{Miret_Roig+2020,
  title = {Dynamical Traceback Age of the {\emph{{$\beta$}}} {{Pictoris}} Moving Group},
  author = {{Miret-Roig}, N. and Galli, P. A. B. and Brandner, W. and Bouy, H. and Barrado, D. and Olivares, J. and Antoja, T. and {Romero-G{\'o}mez}, M. and Figueras, F. and {Lillo-Box}, J.},
  year = 2020,
  month = oct,
  journal = {A\&A},
  volume = {642},
  pages = {A179},
  issn = {0004-6361, 1432-0746},
  doi = {10.1051/0004-6361/202038765},
  urldate = {2026-03-12},
  copyright = {https://creativecommons.org/licenses/by/4.0},
  langid = {english}
}

@article{Stark+2014,
  title = {{{REVEALING ASYMMETRIES IN THE HD}} 181327 {{DEBRIS DISK}}: {{A RECENT MASSIVE COLLISION OR INTERSTELLAR MEDIUM WARPING}}},
  shorttitle = {{{REVEALING ASYMMETRIES IN THE HD}} 181327 {{DEBRIS DISK}}},
  author = {Stark, Christopher C. and Schneider, Glenn and Weinberger, Alycia J. and Debes, John H. and Grady, Carol A. and {Jang-Condell}, Hannah and Kuchner, Marc J.},
  year = 2014,
  month = jun,
  journal = {ApJ},
  volume = {789},
  number = {1},
  pages = {58},
  issn = {0004-637X, 1538-4357},
  doi = {10.1088/0004-637X/789/1/58},
  urldate = {2026-01-20},
  copyright = {http://iopscience.iop.org/info/page/text-and-data-mining},
  langid = {english}
}

@ARTICLE{Morrison+2023,
       author = {{Morrison}, Jane E. and {Dicken}, Daniel and {Argyriou}, Ioannis and {Ressler}, Michael E. and {Gordon}, Karl D. and {Regan}, Michael W. and {Cracraft}, Misty and {Rieke}, George H. and {Engesser}, Michael and {Alberts}, Stacey and {Alvarez-Marquez}, Javier and {Colbert}, James W. and {Fox}, Ori D. and {Gasman}, Danny and {Law}, David R. and {Garcia Marin}, Macarena and {G{\'a}sp{\'a}r}, Andr{\'a}s and {Guillard}, Pierre and {Kendrew}, Sarah and {Labiano}, A. and {Laine}, Seppo and {Noriega-Crespo}, A. and {Shivaei}, Irene and {Sloan}, G.~C.},
        title = "{JWST MIRI Flight Performance: Detector Effects and Data Reduction Algorithms}",
      journal = {\pasp},
         year = 2023,
        month = jul,
       volume = {135},
       number = {1049},
          eid = {075004},
        pages = {075004},
          doi = {10.1088/1538-3873/acdea6},
archivePrefix = {arXiv},
       eprint = {2308.16327},
 primaryClass = {astro-ph.IM},
       adsurl = {https://ui.adsabs.harvard.edu/abs/2023PASP..135g5004M}
}

@ARTICLE{Manning_Barlow_1998,
       author = {{Mannings}, Vincent and {Barlow}, Michael J.},
        title = "{Candidate Main-Sequence Stars with Debris Disks: A New Sample of Vega-like Sources}",
      journal = {\apj},
         year = 1998,
        month = apr,
       volume = {497},
       number = {1},
        pages = {330-341},
          doi = {10.1086/305432},
       adsurl = {https://ui.adsabs.harvard.edu/abs/1998ApJ...497..330M}
}

@ARTICLE{Schneider+2006,
       author = {{Schneider}, Glenn and {Silverstone}, Murray D. and {Hines}, Dean C. and {Augereau}, Jean-Charles and {Pinte}, Christophe and {M{\'e}nard}, Fran{\c{c}}ois and {Krist}, John and {Clampin}, Mark and {Grady}, Carol and {Golimowski}, David and {Ardila}, David and {Henning}, Thomas and {Wolf}, Sebastian and {Rodmann}, Jens},
        title = "{Discovery of an 86 AU Radius Debris Ring around HD 181327}",
      journal = {\apj},
         year = 2006,
        month = oct,
       volume = {650},
       number = {1},
        pages = {414-431},
          doi = {10.1086/506507},
archivePrefix = {arXiv},
       eprint = {astro-ph/0606213},
 primaryClass = {astro-ph},
       adsurl = {https://ui.adsabs.harvard.edu/abs/2006ApJ...650..414S}
}

@ARTICLE{Xie+2025,
       author = {{Xie}, Chen and {Chen}, Christine H. and {Lisse}, Carey M. and {Hines}, Dean C. and {Beck}, Tracy and {Betti}, Sarah K. and {Pinilla-Alonso}, Noem{\'\i} and {Ingebretsen}, Carl and {Worthen}, Kadin and {G{\'a}sp{\'a}r}, Andr{\'a}s and {Wolff}, Schuyler G. and {Bolin}, Bryce T. and {Pueyo}, Laurent and {Perrin}, Marshall D. and {Stansberry}, John A. and {Leisenring}, Jarron M.},
        title = "{Water ice in the debris disk around HD 181327}",
      journal = {\nat},
         year = 2025,
        month = may,
       volume = {641},
       number = {8063},
        pages = {608-611},
          doi = {10.1038/s41586-025-08920-4},
archivePrefix = {arXiv},
       eprint = {2505.08863},
 primaryClass = {astro-ph.EP},
       adsurl = {https://ui.adsabs.harvard.edu/abs/2025Natur.641..608X}
}

@ARTICLE{Kral+2015,
       author = {{Kral}, Q. and {Th{\'e}bault}, P. and {Augereau}, J.-C. and {Boccaletti}, A. and {Charnoz}, S.},
        title = "{Signatures of massive collisions in debris discs. A self-consistent numerical model}",
      journal = {\aap},
         year = 2015,
        month = jan,
       volume = {573},
          eid = {A39},
        pages = {A39},
          doi = {10.1051/0004-6361/201424309},
archivePrefix = {arXiv},
       eprint = {1409.7609},
 primaryClass = {astro-ph.EP},
       adsurl = {https://ui.adsabs.harvard.edu/abs/2015A&A...573A..39K}
}

@ARTICLE{Lagrange+2025,
       author = {{Lagrange}, A.-M. and {Wilkinson}, C. and {M{\^a}lin}, M. and {Boccaletti}, A. and {Perrot}, C. and {Matr{\`a}}, L. and {Combes}, F. and {Beust}, H. and {Rouan}, D. and {Chomez}, A. and {Milli}, J. and {Charnay}, B. and {Mazevet}, S. and {Flasseur}, O. and {Olofsson}, J. and {Bayo}, A. and {Kral}, Q. and {Carter}, A. and {Crotts}, K.~A. and {Delorme}, P. and {Chauvin}, G. and {Thebault}, P. and {Rubini}, P. and {Kiefer}, F. and {Radcliffe}, A. and {Mazoyer}, J. and {Bodrito}, T. and {Stasevic}, S. and {Langlois}, M.},
        title = "{Evidence for a sub-Jovian planet in the young TWA 7 disk}",
      journal = {\nat},
         year = 2025,
        month = jun,
       volume = {642},
       number = {8069},
        pages = {905-908},
          doi = {10.1038/s41586-025-09150-4},
archivePrefix = {arXiv},
       eprint = {2502.15081},
 primaryClass = {astro-ph.EP},
       adsurl = {https://ui.adsabs.harvard.edu/abs/2025Natur.642..905L}
}

@ARTICLE{Laor&Draine+1993,
       author = {{Laor}, Ari and {Draine}, Bruce T.},
        title = "{Spectroscopic Constraints on the Properties of Dust in Active Galactic Nuclei}",
      journal = {\apj},
         year = 1993,
        month = jan,
       volume = {402},
        pages = {441},
          doi = {10.1086/172149},
       adsurl = {https://ui.adsabs.harvard.edu/abs/1993ApJ...402..441L}
}

@ARTICLE{Schneider+2014,
       author = {{Schneider}, Glenn and {Grady}, Carol A. and {Hines}, Dean C. and {Stark}, Christopher C. and {Debes}, John H. and {Carson}, Joe and {Kuchner}, Marc J. and {Perrin}, Marshall D. and {Weinberger}, Alycia J. and {Wisniewski}, John P. and {Silverstone}, Murray D. and {Jang-Condell}, Hannah and {Henning}, Thomas and {Woodgate}, Bruce E. and {Serabyn}, Eugene and {Moro-Martin}, Amaya and {Tamura}, Motohide and {Hinz}, Phillip M. and {Rodigas}, Timothy J.},
        title = "{Probing for Exoplanets Hiding in Dusty Debris Disks: Disk Imaging, Characterization, and Exploration with HST/STIS Multi-roll Coronagraphy}",
      journal = {\aj},
         year = 2014,
        month = oct,
       volume = {148},
       number = {4},
          eid = {59},
        pages = {59},
          doi = {10.1088/0004-6256/148/4/59},
archivePrefix = {arXiv},
       eprint = {1406.7303},
 primaryClass = {astro-ph.IM},
       adsurl = {https://ui.adsabs.harvard.edu/abs/2014AJ....148...59S}
}

@ARTICLE{Marino+2018,
       author = {{Marino}, S. and {Carpenter}, J. and {Wyatt}, M.~C. and {Booth}, M. and {Casassus}, S. and {Faramaz}, V. and {Guzman}, V. and {Hughes}, A.~M. and {Isella}, A. and {Kennedy}, G.~M. and {Matr{\`a}}, L. and {Ricci}, L. and {Corder}, S.},
        title = "{A gap in the planetesimal disc around HD 107146 and asymmetric warm dust emission revealed by ALMA}",
      journal = {\mnras},
         year = 2018,
        month = oct,
       volume = {479},
       number = {4},
        pages = {5423-5439},
          doi = {10.1093/mnras/sty1790},
archivePrefix = {arXiv},
       eprint = {1805.01915},
 primaryClass = {astro-ph.EP},
       adsurl = {https://ui.adsabs.harvard.edu/abs/2018MNRAS.479.5423M}
}

@ARTICLE{Dent+2014,
       author = {{Dent}, W.~R.~F. and {Wyatt}, M.~C. and {Roberge}, A. and {Augereau}, J.-C. and {Casassus}, S. and {Corder}, S. and {Greaves}, J.~S. and {de Gregorio-Monsalvo}, I. and {Hales}, A. and {Jackson}, A.~P. and {Hughes}, A. Meredith and {Lagrange}, A.-M. and {Matthews}, B. and {Wilner}, D.},
        title = "{Molecular Gas Clumps from the Destruction of Icy Bodies in the {\ensuremath{\beta}} Pictoris Debris Disk}",
      journal = {Sci},
         year = 2014,
        month = mar,
       volume = {343},
       number = {6178},
        pages = {1490-1492},
          doi = {10.1126/science.1248726},
archivePrefix = {arXiv},
       eprint = {1404.1380},
 primaryClass = {astro-ph.SR},
       adsurl = {https://ui.adsabs.harvard.edu/abs/2014Sci...343.1490D}
}

@ARTICLE{Telesco+2005,
       author = {{Telesco}, Charles M. and {Fisher}, R. Scott and {Wyatt}, Mark C. and {Dermott}, Stanley F. and {Kehoe}, Thomas J.~J. and {Novotny}, Steven and {Mari{\~n}as}, Naibi and {Radomski}, James T. and {Packham}, Christopher and {De Buizer}, James and {Hayward}, Thomas L.},
        title = "{Mid-infrared images of {\ensuremath{\beta}} Pictoris and the possible role of planetesimal collisions in the central disk}",
      journal = {\nat},
         year = 2005,
        month = jan,
       volume = {433},
       number = {7022},
        pages = {133-136},
          doi = {10.1038/nature03255},
       adsurl = {https://ui.adsabs.harvard.edu/abs/2005Natur.433..133T}
}

@ARTICLE{Weinberger+1999,
       author = {{Weinberger}, A.~J. and {Becklin}, E.~E. and {Schneider}, G. and {Smith}, B.~A. and {Lowrance}, P.~J. and {Silverstone}, M.~D. and {Zuckerman}, B. and {Terrile}, R.~J.},
        title = "{The Circumstellar Disk of HD 141569 Imaged with NICMOS}",
      journal = {\apjl},
         year = 1999,
        month = nov,
       volume = {525},
       number = {1},
        pages = {L53-L56},
          doi = {10.1086/312334},
archivePrefix = {arXiv},
       eprint = {astro-ph/9909097},
 primaryClass = {astro-ph},
       adsurl = {https://ui.adsabs.harvard.edu/abs/1999ApJ...525L..53W}
}

@ARTICLE{Thebault+2023,
       author = {{Thebault}, P. and {Olofsson}, J. and {Kral}, Q.},
        title = "{A reinvestigation of debris disc halos}",
      journal = {\aap},
         year = 2023,
        month = jun,
       volume = {674},
          eid = {A51},
        pages = {A51},
          doi = {10.1051/0004-6361/202345995},
archivePrefix = {arXiv},
       eprint = {2303.17434},
 primaryClass = {astro-ph.EP},
       adsurl = {https://ui.adsabs.harvard.edu/abs/2023A&A...674A..51T}
}

@ARTICLE{fox+2025,
       author = {{Fox}, Chris and {Wiegert}, Paul},
        title = "{A planet as the possible cause of the HD 181327 debris disc asymmetry}",
      journal = {\mnras},
         year = 2026,
        month = sep,
       volume = {551},
       number = {3},
          eid = {stag1600},
        pages = {stag1600},
          doi = {10.1093/mnras/stag1600},
archivePrefix = {arXiv},
       eprint = {2501.01387},
 primaryClass = {astro-ph.EP},
       adsurl = {https://scixplorer.org/abs/2026MNRAS.551g1600F}
}

@ARTICLE{Wilkinson+2024,
       author = {{Wilkinson}, C. and {Charnay}, B. and {Mazevet}, S. and {Lagrange}, A.-M. and {Chomez}, A. and {Squicciarini}, V. and {Panek}, E. and {Mazoyer}, J.},
        title = "{Breaking degeneracies in exoplanetary parameters through self-consistent atmosphere─interior modelling}",
      journal = {\aap},
         year = 2024,
        month = dec,
       volume = {692},
          eid = {A113},
        pages = {A113},
          doi = {10.1051/0004-6361/202348945},
archivePrefix = {arXiv},
       eprint = {2410.04470},
 primaryClass = {astro-ph.EP},
       adsurl = {https://ui.adsabs.harvard.edu/abs/2024A&A...692A.113W}
}

@ARTICLE{phillips+2020,
       author = {{Phillips}, M.~W. and {Tremblin}, P. and {Baraffe}, I. and {Chabrier}, G. and {Allard}, N.~F. and {Spiegelman}, F. and {Goyal}, J.~M. and {Drummond}, B. and {H{\'e}brard}, E.},
        title = "{A new set of atmosphere and evolution models for cool T-Y brown dwarfs and giant exoplanets}",
      journal = {\aap},
         year = 2020,
        month = may,
       volume = {637},
          eid = {A38},
        pages = {A38},
          doi = {10.1051/0004-6361/201937381},
archivePrefix = {arXiv},
       eprint = {2003.13717},
 primaryClass = {astro-ph.SR},
       adsurl = {https://ui.adsabs.harvard.edu/abs/2020A&A...637A..38P}
}

@ARTICLE{Charnay+2018,
       author = {{Charnay}, B. and {B{\'e}zard}, B. and {Baudino}, J.-L. and {Bonnefoy}, M. and {Boccaletti}, A. and {Galicher}, R.},
        title = "{A Self-consistent Cloud Model for Brown Dwarfs and Young Giant Exoplanets: Comparison with Photometric and Spectroscopic Observations}",
      journal = {\apj},
         year = 2018,
        month = feb,
       volume = {854},
       number = {2},
          eid = {172},
        pages = {172},
          doi = {10.3847/1538-4357/aaac7d},
archivePrefix = {arXiv},
       eprint = {1711.11483},
 primaryClass = {astro-ph.EP},
       adsurl = {https://ui.adsabs.harvard.edu/abs/2018ApJ...854..172C}
}

@ARTICLE{Engler+2025,
       author = {{Engler}, N. and {Milli}, J. and {Pawellek}, N. and {Gratton}, R. and {Th{\'e}bault}, P. and {Lazzoni}, C. and {Olofsson}, J. and {Schmid}, H.~M. and {Ulmer-Moll}, S. and {Perrot}, C. and {Augereau}, J.-C. and {Desidera}, S. and {Chauvin}, G. and {Janson}, M. and {Xie}, C. and {Henning}, Th. and {Boccaletti}, A. and {Brown-Sevilla}, S.~B. and {Choquet}, E. and {Dominik}, C. and {Ginski}, C. and {Zurlo}, A. and {Feldt}, M. and {Fusco}, T. and {Girard}, J.~H. and {Gisler}, D. and {van Holstein}, R.~G. and {Langlois}, M. and {Maire}, A.-L. and {Mesa}, D. and {Rabou}, P. and {Rodet}, L. and {Samland}, M. and {Schmidt}, T. and {Vigan}, A.},
        title = "{Characterization of debris disks observed with SPHERE}",
      journal = {\aap},
         year = 2025,
        month = dec,
       volume = {704},
          eid = {A21},
        pages = {A21},
          doi = {10.1051/0004-6361/202554953},
archivePrefix = {arXiv},
       eprint = {2512.03128},
 primaryClass = {astro-ph.EP},
       adsurl = {https://ui.adsabs.harvard.edu/abs/2025A&A...704A..21E}
}

@ARTICLE{Smith+1984,
       author = {{Smith}, B.~A. and {Terrile}, R.~J.},
        title = "{A Circumstellar Disk around {\ensuremath{\beta}} Pictoris}",
      journal = {Sci},
         year = 1984,
        month = dec,
       volume = {226},
       number = {4681},
        pages = {1421-1424},
          doi = {10.1126/science.226.4681.1421},
       adsurl = {https://ui.adsabs.harvard.edu/abs/1984Sci...226.1421S}
}

@ARTICLE{Rebollido+2024,
       author = {{Rebollido}, Isabel and {Stark}, Christopher C. and {Kammerer}, Jens and {Perrin}, Marshall D. and {Lawson}, Kellen and {Pueyo}, Laurent and {Chen}, Christine and {Hines}, Dean and {Girard}, Julien H. and {Worthen}, Kadin and {Ingerbretsen}, Carl and {Betti}, Sarah and {Clampin}, Mark and {Golimowski}, David and {Hoch}, Kielan and {Lewis}, Nikole K. and {Lu}, Cicero X. and {van der Marel}, Roeland P. and {Rickman}, Emily and {Seager}, Sara and {Soummer}, R{\'e}mi and {Valenti}, Jeff A. and {Ward-Duong}, Kimberly and {Mountain}, C. Matt},
        title = "{JWST-TST High Contrast: Asymmetries, Dust Populations, and Hints of a Collision in the {\ensuremath{\beta}} Pictoris Disk with NIRCam and MIRI}",
      journal = {\aj},
         year = 2024,
        month = feb,
       volume = {167},
       number = {2},
          eid = {69},
        pages = {69},
          doi = {10.3847/1538-3881/ad1759},
archivePrefix = {arXiv},
       eprint = {2401.05271},
 primaryClass = {astro-ph.EP},
       adsurl = {https://ui.adsabs.harvard.edu/abs/2024AJ....167...69R}
}

@ARTICLE{Pantin+1997,
       author = {{Pantin}, E. and {Lagage}, P.~O. and {Artymowicz}, P.},
        title = "{Mid-infrared images and models of the beta Pictoris dust disk}",
      journal = {\aap},
         year = 1997,
        month = nov,
       volume = {327},
        pages = {1123-1136},
       adsurl = {https://ui.adsabs.harvard.edu/abs/1997A&A...327.1123P}
}

@INPROCEEDINGS{Lajoie+2016,
       author = {{Lajoie}, Charles-Philippe and {Soummer}, R{\'e}mi and {Pueyo}, Laurent and {Hines}, Dean C. and {Nelan}, Edmund P. and {Perrin}, Marshall and {Clampin}, Mark and {Isaacs}, John C.},
        title = "{Small-grid dithers for the JWST coronagraphs}",
    booktitle = {Space Telescopes and Instrumentation 2016: Optical, Infrared, and Millimeter Wave},
         year = 2016,
       editor = {{MacEwen}, Howard A. and {Fazio}, Giovanni G. and {Lystrup}, Makenzie and {Batalha}, Natalie and {Siegler}, Nicholas and {Tong}, Edward C.},
       series = {Society of Photo-Optical Instrumentation Engineers (SPIE) Conference Series},
       volume = {9904},
        month = jul,
          eid = {99045K},
        pages = {99045K},
          doi = {10.1117/12.2233032},
       adsurl = {https://ui.adsabs.harvard.edu/abs/2016SPIE.9904E..5KL}
}

@ARTICLE{Soummer+2012,
       author = {{Soummer}, R{\'e}mi and {Pueyo}, Laurent and {Larkin}, James},
        title = "{Detection and Characterization of Exoplanets and Disks Using Projections on Karhunen-Lo{\`e}ve Eigenimages}",
      journal = {\apjl},
         year = 2012,
        month = aug,
       volume = {755},
       number = {2},
          eid = {L28},
        pages = {L28},
          doi = {10.1088/2041-8205/755/2/L28},
archivePrefix = {arXiv},
       eprint = {1207.4197},
 primaryClass = {astro-ph.IM},
       adsurl = {https://ui.adsabs.harvard.edu/abs/2012ApJ...755L..28S}
}

@ARTICLE{Ren+2018,
       author = {{Ren}, Bin and {Pueyo}, Laurent and {Zhu}, Guangtun Ben and {Debes}, John and {Duch{\^e}ne}, Gaspard},
        title = "{Non-negative Matrix Factorization: Robust Extraction of Extended Structures}",
      journal = {\apj},
         year = 2018,
        month = jan,
       volume = {852},
       number = {2},
          eid = {104},
        pages = {104},
          doi = {10.3847/1538-4357/aaa1f2},
archivePrefix = {arXiv},
       eprint = {1712.10317},
 primaryClass = {astro-ph.IM},
       adsurl = {https://ui.adsabs.harvard.edu/abs/2018ApJ...852..104R}
}

@ARTICLE{Dohnanyi+1969,
       author = {{Dohnanyi}, J.~S.},
        title = "{Collisional Model of Asteroids and Their Debris}",
      journal = {\jgr},
         year = 1969,
        month = may,
       volume = {74},
        pages = {2531-2554},
          doi = {10.1029/JB074i010p02531},
       adsurl = {https://ui.adsabs.harvard.edu/abs/1969JGR....74.2531D}
}

@ARTICLE{Hog+2000,
       author = {{H{\o}g}, E. and {Fabricius}, C. and {Makarov}, V.~V. and {Urban}, S. and {Corbin}, T. and {Wycoff}, G. and {Bastian}, U. and {Schwekendiek}, P. and {Wicenec}, A.},
        title = "{The Tycho-2 catalogue of the 2.5 million brightest stars}",
      journal = {\aap},
         year = 2000,
        month = mar,
       volume = {355},
        pages = {L27-L30},
       adsurl = {https://ui.adsabs.harvard.edu/abs/2000A&A...355L..27H}
}

@ARTICLE{Reggiani+2024,
       author = {{Reggiani}, Henrique and {Galarza}, Jhon Yana and {Schlaufman}, Kevin C. and {Sing}, David K. and {Healy}, Brian F. and {McWilliam}, Andrew and {Lothringer}, Joshua D. and {Pueyo}, Laurent},
        title = "{Insight into the Formation of {\ensuremath{\beta}} Pic b through the Composition of Its Parent Protoplanetary Disk as Revealed by the {\ensuremath{\beta}} Pic Moving Group Member HD 181327}",
      journal = {\aj},
         year = 2024,
        month = jan,
       volume = {167},
       number = {1},
          eid = {45},
        pages = {45},
          doi = {10.3847/1538-3881/ad0f93},
archivePrefix = {arXiv},
       eprint = {2311.12210},
 primaryClass = {astro-ph.SR},
       adsurl = {https://ui.adsabs.harvard.edu/abs/2024AJ....167...45R}
}

@ARTICLE{Thebault+2019,
       author = {{Thebault}, P. and {Kral}, Q.},
        title = "{Is there more than meets the eye? Presence and role of sub-micron grains in debris discs}",
      journal = {\aap},
         year = 2019,
        month = jun,
       volume = {626},
          eid = {A24},
        pages = {A24},
          doi = {10.1051/0004-6361/201935341},
archivePrefix = {arXiv},
       eprint = {1904.05395},
 primaryClass = {astro-ph.EP},
       adsurl = {https://ui.adsabs.harvard.edu/abs/2019A&A...626A..24T}
}

@INPROCEEDINGS{Gaspar+2026,
       author = {{Gaspar}, Andras and {Rieke}, George and {Wolff}, Schuyler and {Leisenring}, Jarron and {Su}, Kate and {Beichman}, Charles and {Llop-Sayson}, Jorge and {Ygouf}, Marie and {Sefilian}, Antranik},
        title = "{Results from the JWST GTO NIRCam and MIRI Debris Disk programs}",
    booktitle = {American Astronomical Society Meeting Abstracts},
         year = 2026,
       series = {American Astronomical Society Meeting Abstracts},
       volume = {247},
        month = feb,
          eid = {132.03},
        pages = {132.03},
       adsurl = {https://scixplorer.org/abs/2026AAS...24713203G}
}

@ARTICLE{Wilkinson+2026,
       author = {{Wilkinson}, Christian and {Wehrung-Montpezat}, Jonas and {Charnay}, Benjamin and {M{\^a}lin}, Mathilde and {Delaye}, Lukas and {Lagrange}, Anne-Marie and {Squicciarini}, Vito and {Mazoyer}, Johan and {Mazevet}, St{\'e}phane and {Perrier}, Baptiste},
        title = "{A semi-analytical surrogate model for giant planet evolution: bypassing ordinary differential equation solvers with localised thermodynamics, softplus asymptotes, and B-spline photometry}",
      journal = {arXiv e-prints},
         year = 2026,
        month = aug,
          eid = {arXiv:2608.29421},
        pages = {arXiv:2608.29421},
          doi = {10.48550/arXiv.2608.29421},
archivePrefix = {arXiv},
       eprint = {2608.29421},
 primaryClass = {astro-ph.EP},
       adsurl = {https://ui.adsabs.harvard.edu/abs/2026arXiv260829421W}
}

@INPROCEEDINGS{Delorme+2017,
       author = {{Delorme}, P. and {Meunier}, N. and {Albert}, D. and {Lagadec}, E. and {Le Coroller}, H. and {Galicher}, R. and {Mouillet}, D. and {Boccaletti}, A. and {Mesa}, D. and {Meunier}, J.-C. and {Beuzit}, J.-L. and {Lagrange}, A.-M. and {Chauvin}, G. and {Sapone}, A. and {Langlois}, M. and {Maire}, A.-L. and {Montarg{\`e}s}, M. and {Gratton}, R. and {Vigan}, A. and {Surace}, C.},
        title = "{The SPHERE Data Center: a reference for high contrast imaging processing}",
    booktitle = {SF2A-2017: Proceedings of the Annual meeting of the French Society of Astronomy and Astrophysics},
         year = 2017,
       editor = {{Reyl{\'e}}, C. and {Di Matteo}, P. and {Herpin}, F. and {Lagadec}, E. and {Lan{\c{c}}on}, A. and {Meliani}, Z. and {Royer}, F.},
        month = dec,
        pages = {Di},
          doi = {10.48550/arXiv.1712.06948},
archivePrefix = {arXiv},
       eprint = {1712.06948},
 primaryClass = {astro-ph.IM},
       adsurl = {https://ui.adsabs.harvard.edu/abs/2017sf2a.conf..347D}
}

@ARTICLE{Skaf+2023,
       author = {{Skaf}, Nour and {Boccaletti}, Anthony and {Pantin}, Eric and {Thebault}, Philippe and {Kral}, Quentin and {Danielski}, Camilla and {Galicher}, Raphael and {Milli}, Julien and {Lagrange}, Anne-Marie and {Baruteau}, Cl{\'e}ment and {Kenworthy}, Matthew and {Absil}, Olivier and {Langlois}, Maud and {Olofsson}, Johan and {Chauvin}, Gael and {Huelamo}, Nuria and {Delorme}, Philippe and {Charnay}, Benjamin and {Guyon}, Olivier and {Bonnefoy}, Michael and {Cantalloube}, Faustine and {Hoeijmakers}, H. Jens and {K{\"a}ufl}, Ulli and {Kasper}, Markus and {Maire}, Anne-Lise and {M{\^a}lin}, Mathilde and {Siebenmorgen}, Ralf and {Snellen}, Ignas and {Zins}, G{\'e}rard},
        title = "{The {\ensuremath{\beta}} Pictoris system: Setting constraints on the planet and the disk structures at mid-IR wavelengths with NEAR}",
      journal = {\aap},
         year = 2023,
        month = jul,
       volume = {675},
          eid = {A35},
        pages = {A35},
          doi = {10.1051/0004-6361/202245143},
archivePrefix = {arXiv},
       eprint = {2303.15155},
 primaryClass = {astro-ph.EP},
       adsurl = {https://ui.adsabs.harvard.edu/abs/2023A&A...675A..35S}
}

@ARTICLE{Gaia+2021,
       author = {{Gaia Collaboration} and {Brown}, A.~G.~A. and {Vallenari}, A. and {Prusti}, T. and {de Bruijne}, J.~H.~J. and {Babusiaux}, C. and {Biermann}, M. and {Creevey}, O.~L. and {Evans}, D.~W. and {Eyer}, L. and {Hutton}, A. and {Jansen}, F. and {Jordi}, C. and {Klioner}, S.~A. and {Lammers}, U. and {Lindegren}, L. and {Luri}, X. and {Mignard}, F. and {Panem}, C. and {Pourbaix}, D. and {Randich}, S. and {Sartoretti}, P. and {Soubiran}, C. and {Walton}, N.~A. and {Arenou}, F. and {Bailer-Jones}, C.~A.~L. and {Bastian}, U. and {Cropper}, M. and {Drimmel}, R. and {Katz}, D. and {Lattanzi}, M.~G. and {van Leeuwen}, F. and {Bakker}, J. and {Cacciari}, C. and {Casta{\~n}eda}, J. and {De Angeli}, F. and {Ducourant}, C. and {Fabricius}, C. and {Fouesneau}, M. and {Fr{\'e}mat}, Y. and {Guerra}, R. and {Guerrier}, A. and {Guiraud}, J. and {Jean-Antoine Piccolo}, A. and {Masana}, E. and {Messineo}, R. and {Mowlavi}, N. and {Nicolas}, C. and {Nienartowicz}, K. and {Pailler}, F. and {Panuzzo}, P. and {Riclet}, F. and {Roux}, W. and {Seabroke}, G.~M. and {Sordo}, R. and {Tanga}, P. and {Th{\'e}venin}, F. and {Gracia-Abril}, G. and {Portell}, J. and {Teyssier}, D. and {Altmann}, M. and {Andrae}, R. and {Bellas-Velidis}, I. and {Benson}, K. and {Berthier}, J. and {Blomme}, R. and {Brugaletta}, E. and {Burgess}, P.~W. and {Busso}, G. and {Carry}, B. and {Cellino}, A. and {Cheek}, N. and {Clementini}, G. and {Damerdji}, Y. and {Davidson}, M. and {Delchambre}, L. and {Dell'Oro}, A. and {Fern{\'a}ndez-Hern{\'a}ndez}, J. and {Galluccio}, L. and {Garc{\'\i}a-Lario}, P. and {Garcia-Reinaldos}, M. and {Gonz{\'a}lez-N{\'u}{\~n}ez}, J. and {Gosset}, E. and {Haigron}, R. and {Halbwachs}, J.-L. and {Hambly}, N.~C. and {Harrison}, D.~L. and {Hatzidimitriou}, D. and {Heiter}, U. and {Hern{\'a}ndez}, J. and {Hestroffer}, D. and {Hodgkin}, S.~T. and {Holl}, B. and {Jan{\ss}en}, K. and {Jevardat de Fombelle}, G. and {Jordan}, S. and {Krone-Martins}, A. and {Lanzafame}, A.~C. and {L{\"o}ffler}, W. and {Lorca}, A. and {Manteiga}, M. and {Marchal}, O. and {Marrese}, P.~M. and {Moitinho}, A. and {Mora}, A. and {Muinonen}, K. and {Osborne}, P. and {Pancino}, E. and {Pauwels}, T. and {Petit}, J.-M. and {Recio-Blanco}, A. and {Richards}, P.~J. and {Riello}, M. and {Rimoldini}, L. and {Robin}, A.~C. and {Roegiers}, T. and {Rybizki}, J. and {Sarro}, L.~M. and {Siopis}, C. and {Smith}, M. and {Sozzetti}, A. and {Ulla}, A. and {Utrilla}, E. and {van Leeuwen}, M. and {van Reeven}, W. and {Abbas}, U. and {Abreu Aramburu}, A. and {Accart}, S. and {Aerts}, C. and {Aguado}, J.~J. and {Ajaj}, M. and {Altavilla}, G. and {{\'A}lvarez}, M.~A. and {{\'A}lvarez Cid-Fuentes}, J. and {Alves}, J. and {Anderson}, R.~I. and {Anglada Varela}, E. and {Antoja}, T. and {Audard}, M. and {Baines}, D. and {Baker}, S.~G. and {Balaguer-N{\'u}{\~n}ez}, L. and {Balbinot}, E. and {Balog}, Z. and {Barache}, C. and {Barbato}, D. and {Barros}, M. and {Barstow}, M.~A. and {Bartolom{\'e}}, S. and {Bassilana}, J.-L. and {Bauchet}, N. and {Baudesson-Stella}, A. and {Becciani}, U. and {Bellazzini}, M. and {Bernet}, M. and {Bertone}, S. and {Bianchi}, L. and {Blanco-Cuaresma}, S. and {Boch}, T. and {Bombrun}, A. and {Bossini}, D. and {Bouquillon}, S. and {Bragaglia}, A. and {Bramante}, L. and {Breedt}, E. and {Bressan}, A. and {Brouillet}, N. and {Bucciarelli}, B. and {Burlacu}, A. and {Busonero}, D. and {Butkevich}, A.~G. and {Buzzi}, R. and {Caffau}, E. and {Cancelliere}, R. and {C{\'a}novas}, H. and {Cantat-Gaudin}, T. and {Carballo}, R. and {Carlucci}, T. and {Carnerero}, M.~I. and {Carrasco}, J.~M. and {Casamiquela}, L. and {Castellani}, M. and {Castro-Ginard}, A. and {Castro Sampol}, P. and {Chaoul}, L. and {Charlot}, P. and {Chemin}, L. and {Chiavassa}, A. and {Cioni}, M.-R.~L. and {Comoretto}, G. and {Cooper}, W.~J. and {Cornez}, T. and {Cowell}, S. and {Crifo}, F. and {Crosta}, M. and {Crowley}, C. and {Dafonte}, C. and {Dapergolas}, A. and {David}, M. and {David}, P.},
        title = "{Gaia Early Data Release 3. Summary of the contents and survey properties}",
      journal = {\aap},
         year = 2021,
        month = may,
       volume = {649},
          eid = {A1},
        pages = {A1},
          doi = {10.1051/0004-6361/202039657},
archivePrefix = {arXiv},
       eprint = {2012.01533},
 primaryClass = {astro-ph.GA},
       adsurl = {https://ui.adsabs.harvard.edu/abs/2021A&A...649A...1G}
}

@INPROCEEDINGS{Allard+2014,
       author = {{Allard}, F.},
        title = "{The BT-Settl Model Atmospheres for Stars, Brown Dwarfs and Planets}",
    booktitle = {Exploring the Formation and Evolution of Planetary Systems},
         year = 2014,
       editor = {{Booth}, Mark and {Matthews}, Brenda C. and {Graham}, James R.},
       series = {IAU Symposium},
       volume = {299},
        month = jan,
        pages = {271-272},
          doi = {10.1017/S1743921313008545},
       adsurl = {https://ui.adsabs.harvard.edu/abs/2014IAUS..299..271A}
}

@ARTICLE{Marois+2006,
       author = {{Marois}, Christian and {Lafreni{\`e}re}, David and {Doyon}, Ren{\'e} and {Macintosh}, Bruce and {Nadeau}, Daniel},
        title = "{Angular Differential Imaging: A Powerful High-Contrast Imaging Technique}",
      journal = {\apj},
         year = 2006,
        month = apr,
       volume = {641},
       number = {1},
        pages = {556-564},
          doi = {10.1086/500401},
archivePrefix = {arXiv},
       eprint = {astro-ph/0512335},
 primaryClass = {astro-ph},
       adsurl = {https://ui.adsabs.harvard.edu/abs/2006ApJ...641..556M}
}

@ARTICLE{Perrot+2023,
       author = {{Perrot}, Cl{\'e}ment and {Olofsson}, Johan and {Kral}, Quentin and {Th{\'e}bault}, Philippe and {Montesinos}, Mat{\'\i}as and {Kennedy}, Grant and {Bayo}, Amelia and {Iglesias}, Daniela and {van Holstein}, Rob and {Pinte}, Christophe},
        title = "{Morphology of the gas-rich debris disk around HD 121617 with SPHERE observations in polarized light}",
      journal = {\aap},
         year = 2023,
        month = may,
       volume = {673},
          eid = {A39},
        pages = {A39},
          doi = {10.1051/0004-6361/202244694},
archivePrefix = {arXiv},
       eprint = {2302.07057},
 primaryClass = {astro-ph.EP},
       adsurl = {https://ui.adsabs.harvard.edu/abs/2023A&A...673A..39P}
}

@ARTICLE{Kranhold+2026,
       author = {{Kranhold}, C. and {Sadeghi}, A. and {Harries}, D. and {Mutschke}, H. and {Vegesna}, S.~V. and {Langenhorst}, F. and {Stanca}, S.~E. and {Plentz}, J. and {Kr{\"u}ger}, H.},
        title = "{Iron(II) sulphides in cosmic dust: Optical constants depending on iron deficiency and temperature}",
      journal = {\aap},
         year = 2026,
        month = jul,
       volume = {711},
          eid = {A106},
        pages = {A106},
          doi = {10.1051/0004-6361/202659441},
       adsurl = {https://ui.adsabs.harvard.edu/abs/2026A&A...711A.106K}
}

@ARTICLE{Hudgins+1993,
       author = {{Hudgins}, D.~M. and {Sandford}, S.~A. and {Allamandola}, L.~J. and {Tielens}, A.~G.~G.~M.},
        title = "{Mid- and Far-Infrared Spectroscopy of Ices: Optical Constants and Integrated Absorbances}",
      journal = {\apjs},
         year = 1993,
        month = jun,
       volume = {86},
        pages = {713},
          doi = {10.1086/191796},
       adsurl = {https://ui.adsabs.harvard.edu/abs/1993ApJS...86..713H}
}

@ARTICLE{Bruggeman+1935,
       author = {{Bruggeman}, D.~A.~G.},
        title = "{Berechnung verschiedener physikalischer Konstanten von heterogenen Substanzen. I. Dielektrizit{\"a}tskonstanten und Leitf{\"a}higkeiten der Mischk{\"o}rper aus isotropen Substanzen}",
      journal = {Annalen der Physik},
         year = 1935,
        month = jan,
       volume = {416},
       number = {7},
        pages = {636-664},
          doi = {10.1002/andp.19354160705},
       adsurl = {https://ui.adsabs.harvard.edu/abs/1935AnP...416..636B}
}

@ARTICLE{Matra+2019,
       author = {{Matr{\`a}}, L. and {Wyatt}, M.~C. and {Wilner}, D.~J. and {Dent}, W.~R.~F. and {Marino}, S. and {Kennedy}, G.~M. and {Milli}, J.},
        title = "{Kuiper Belt-like Hot and Cold Populations of Planetesimal Inclinations in the {\ensuremath{\beta}} Pictoris Belt Revealed by ALMA}",
      journal = {\aj},
         year = 2019,
        month = apr,
       volume = {157},
       number = {4},
          eid = {135},
        pages = {135},
          doi = {10.3847/1538-3881/ab06c0},
archivePrefix = {arXiv},
       eprint = {1902.04081},
 primaryClass = {astro-ph.EP},
       adsurl = {https://ui.adsabs.harvard.edu/abs/2019AJ....157..135M}
}

@ARTICLE{Wyatt+2006,
       author = {{Wyatt}, M.~C.},
        title = "{Dust in Resonant Extrasolar Kuiper Belts: Grain Size and Wavelength Dependence of Disk Structure}",
      journal = {\apj},
         year = 2006,
        month = mar,
       volume = {639},
       number = {2},
        pages = {1153-1165},
          doi = {10.1086/499487},
archivePrefix = {arXiv},
       eprint = {astro-ph/0511219},
 primaryClass = {astro-ph},
       adsurl = {https://ui.adsabs.harvard.edu/abs/2006ApJ...639.1153W}
}

@ARTICLE{Wyatt+2003,
       author = {{Wyatt}, M.~C.},
        title = "{Resonant Trapping of Planetesimals by Planet Migration: Debris Disk Clumps and Vega's Similarity to the Solar System}",
      journal = {\apj},
         year = 2003,
        month = dec,
       volume = {598},
       number = {2},
        pages = {1321-1340},
          doi = {10.1086/379064},
archivePrefix = {arXiv},
       eprint = {astro-ph/0308253},
 primaryClass = {astro-ph},
       adsurl = {https://ui.adsabs.harvard.edu/abs/2003ApJ...598.1321W}
}

\begin{appendix}

\section{Coronagraphic image in roll 1}

\begin{figure}[H]
    \centering
    \resizebox{\hsize}{!}{\includegraphics{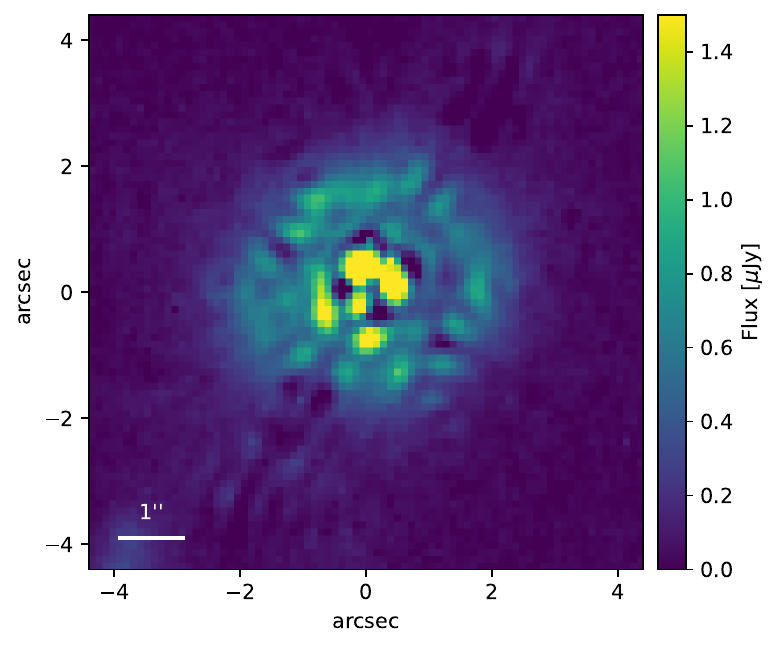}}
    \caption{MIRI coronagraphic image at F1140C of the disk of \HD181 in roll 1. North is up, east is left.}
    \label{fig:roll1}
\end{figure}

\section{Sources in the field of view}

Ten sources are identified in the MIRI field of view. The source S1 refers to the potential source revealed after subtracting the disk model. Most sources, but S4, are point sources, the latter being definitely a background galaxy. 
We measured the flux of each point source using aperture photometry and a negative point source injection. The fluxes provided in Tab. \ref{tab:bgdsources} are obtained by averaging both methods. The negative injection also provides an estimation of the source coordinates, while the position is allowed to vary by a few pixels in the minimization. 

\begin{figure}[H]
    \centering
    \resizebox{\hsize}{!}{\includegraphics{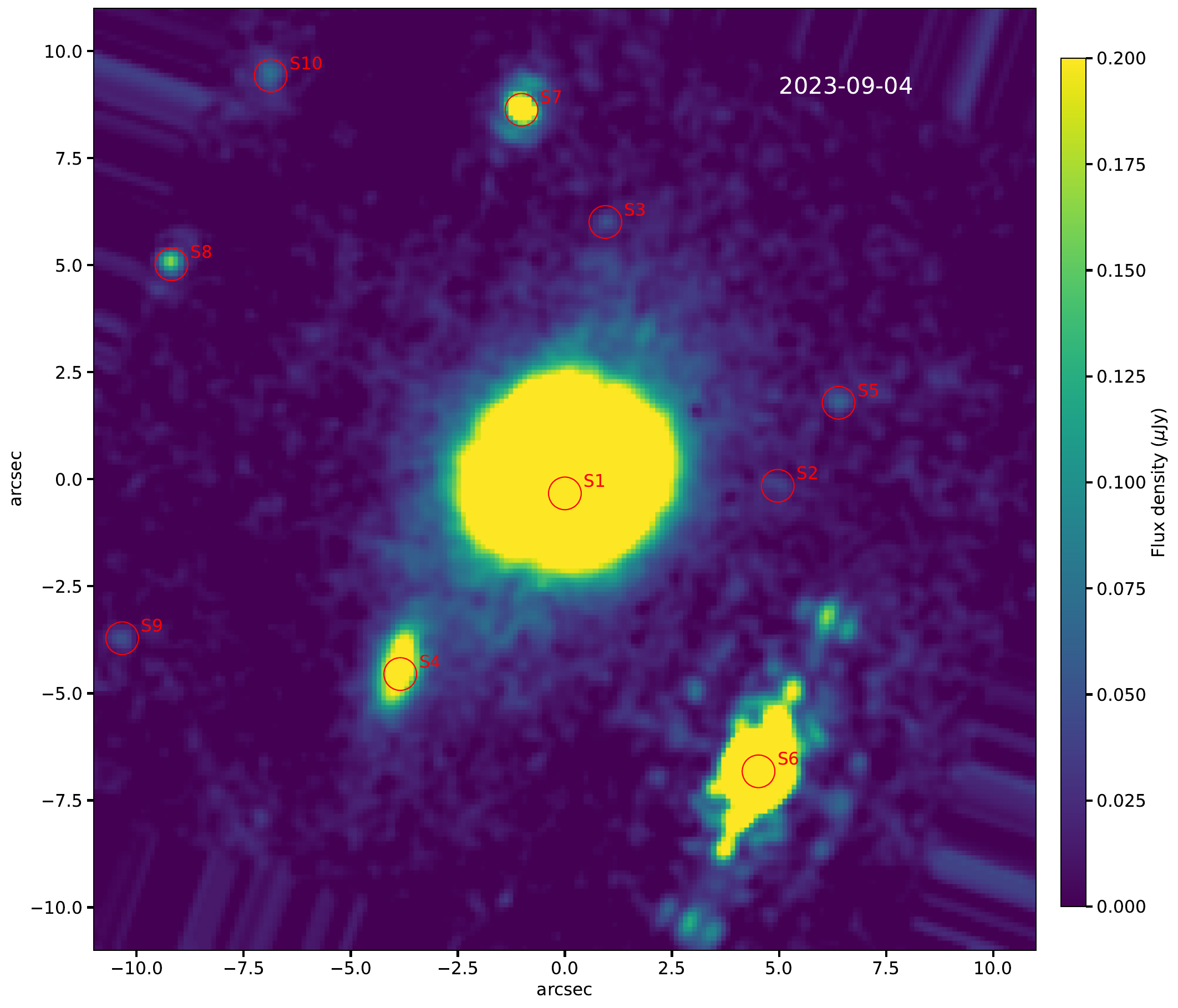}}
    \caption{All ten sources identified in the $22\times22''$ field of view.}
    \label{appendix:sources}
\end{figure}

\begin{table}
    \centering
    \caption{Positions and fluxes for all sources detected in the field.}
    \begin{tabular}{c c c c}
        \hline
        \hline \\ [-1.5 ex]
        Sources label & $\Delta$RA [$\arcsec$] & $\Delta$DEC [$\arcsec$] & Flux [$\mu$Jy]  \\ 
        \hline \\ [-1.5 ex]
        S2 & -4.91 & -0.21 & $2.62\pm0.79$\\
        S3 & -0.89 & 5.93 & $2.60\pm0.50$\\
        S4 & 3.90 & -4.61 & $22.54\pm9.12$\\
        S5 & -6.34 & 1.73 & $3.12\pm0.55$\\
        S6 & -4.47 & -6.85 & $425.75\pm23.94$\\
        S7 & 1.07 & 8.57 & $23.70\pm2.72$\\
        S8 & 9.25 & 5.00 & $7.03\pm0.28$\\
        S9 & 10.39 & -3.77 & $2.16\pm0.42$\\
        S10 & 6.93 & 9.38 & $3.92\pm1.11$\\ \hline
    \end{tabular}
    \label{tab:bgdsources}
\end{table}

\section{Coronagraphic map}
\begin{figure}[H]
    \centering
    \resizebox{\hsize}{!}{\includegraphics{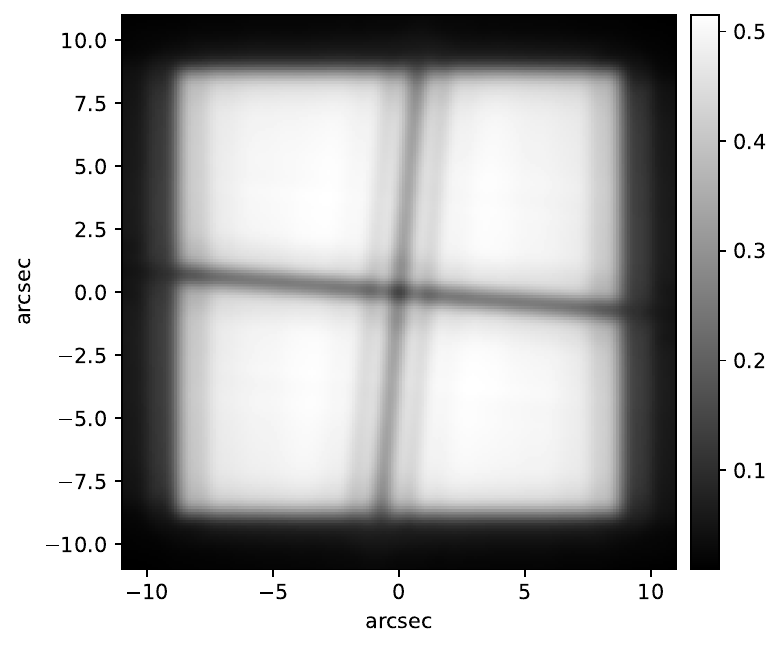}}
    \caption{{Instrumental response of the 4QPM coronagraph at 11.40 $\mu$m, obtained by summing the coronagraphic images computed over a (200$\times$200)-pixel grid of source positions.}}
    \label{appendix:flat_map}
\end{figure}

\section{Ratio scattering/thermal emission}
\label{appendix:scatt/thermal}

For a reference model with r$_c$=90 au, and inner/outer power law \ain=9 and \aout=-5, Tab.~\ref{tab:qabs,qsca,gsca} presents the key parameters used to calculate both the thermal emission and scattered-light fluxes at $\lambda=11.40\,\mu$m. The absorption Q$_{abs}$ and scattering Q$_{sca}$ efficiencies have been computed with Mie theory based on the optical constants for astronomical silicates from \cite{Laor&Draine+1993}.

\begin{figure}
    \centering
    \resizebox{\hsize}{!}{\includegraphics{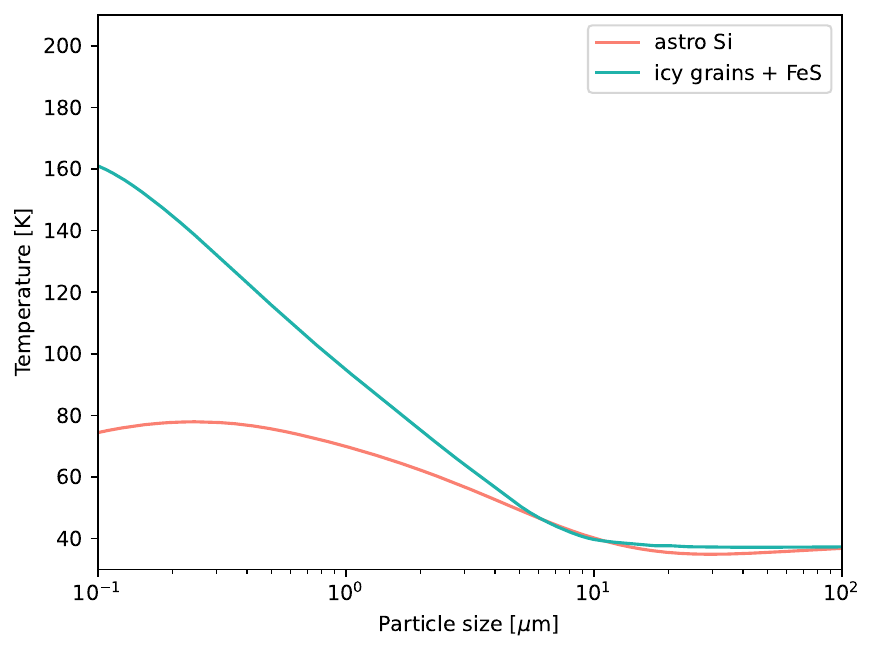}}
    \caption{{Grain temperature as a function of grain size, for grain sizes ranging from 0.1 $\mu$m to 100 $\mu$m at a distance of 90 au from the star. The cyan line corresponds to a mixture of icy grains and FeS (see Sect.\ref{section:disk_params}) and the orange line corresponds to silicate grains.}}
    \label{fig:TvsAmin}
\end{figure}

For the thermal emission, the radiative equilibrium equation is solved for each grain size a :  
\begin{equation}
    \mathrm{\int Q^{a}_{abs}(a, \lambda)~J(\lambda)~d\lambda = \int Q^{a}_{abs}(a, \lambda)~B(\lambda, T_g)~d\lambda}
\end{equation}
where $J(\lambda)$ is the mean intensity of the stellar radiation field at the grain's position. $\mathrm{B(\lambda, T_g)}$ is the Planck function at the grain temperature T$_g$. In practice, T$_g$ is obtained by interpolating the local absorbed stellar power over a pre-calculated grid of radiative equilibrium solutions. For the smallest grains {of astronomical silicates} ($a = 0.1\,\mu$m), the equilibrium temperature is around 78\,K and decreases with increasing grain size (Fig. \ref{fig:TvsAmin}). 

\begin{figure}[H]
    \centering
    \resizebox{\hsize}{!}{\includegraphics{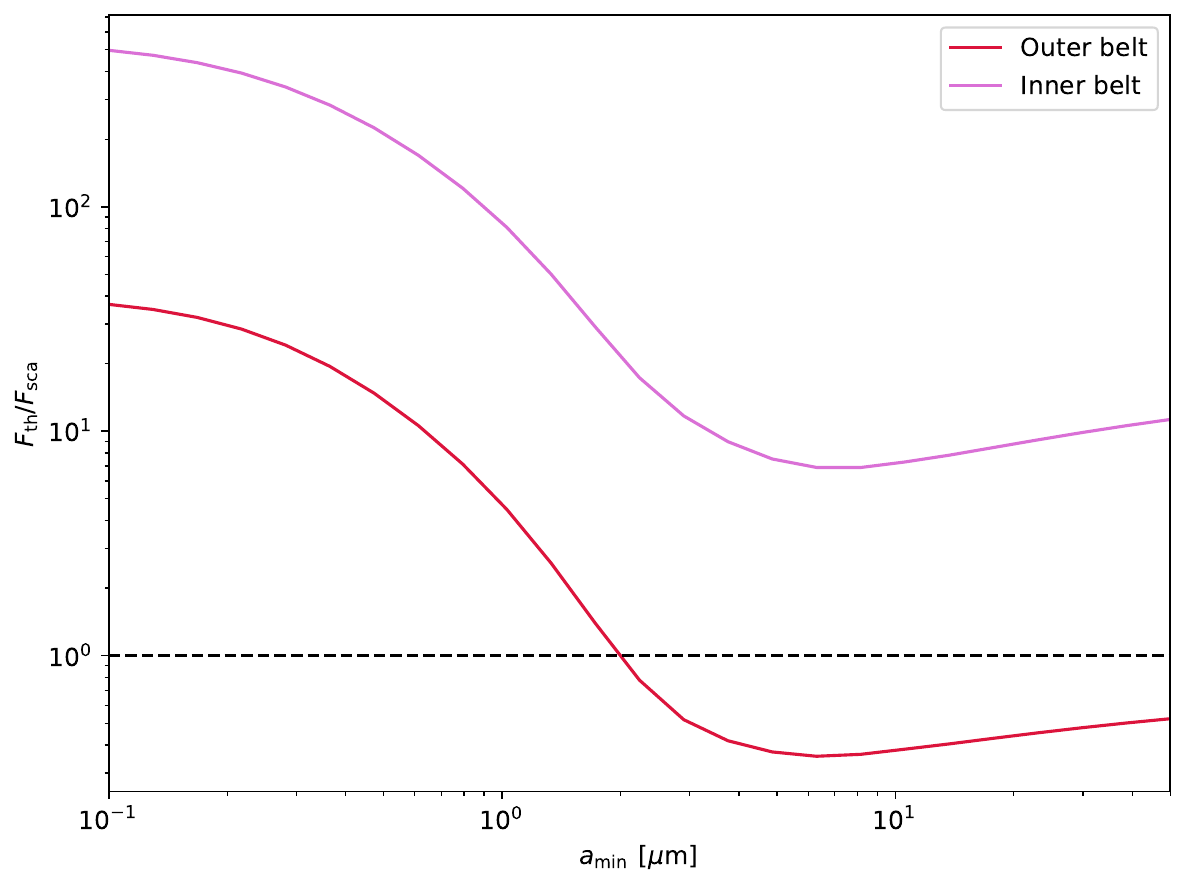}}
    \caption{Ratios of the thermal emission and the scattered-light emission as a function of the minimum grain size of a silicate grain size distribution following a$^{-3.5}$, where a is the grain radius, for both inner (purple line) and outer (red line) belts. The horizontal dashed grey line indicates the value at which the scattered-light emission becomes equal to the thermal emission, corresponding to a minimum grain size of $\sim 2~\mu$m for the typical outer belt. For the outer belt, the model assumes a radius of r$_c$=87.5 au, an inner slope $\alpha_{in}$=10 and an outer slope $\alpha_{out}$=-3. For the outer belt, the model assumes a radius of r$_c$=25 au, an inner slope $\alpha_{in}$=3 and an outer slope $\alpha_{out}$=-2.}
    \label{fig:ratio_scat_therm}
\end{figure}

As shown in Fig. \ref{fig:ratio_scat_therm}, the emission from the inner belt is dominated by thermal emission by at least 2 orders of magnitude for all grain sizes. However, for grain sizes larger than $\sim$2 $\mu$m, scattered-light emission becomes the dominant contribution.

\begin{table}[H]
    \centering
    \caption{Optical properties used for the disk models for two representative grain radii. Q$_{abs}$ and Q$_{sca}$ are the absorption and scattering efficiencies, respectively.}
    \begin{tabular}{@{\extracolsep{5pt}}ccc@{}} 
        \hline 
        \hline \\ [-1.5 ex]
        Optical properties &  0.1 $\mu$m & 1.0 $\mu$m  \\ 
        \hline \\ [-1.5 ex]
        Q$_{abs}$ & 0.07 & 0.92  \\
        Q$_{sca}$ & 1.1$\times$10$^{-5}$ & 0.12 \\
        \hline
    \end{tabular}
    \label{tab:qabs,qsca,gsca}
\end{table}

\section{Masks used for fitting the models}
\label{appendix:mask}

\begin{figure}[H]
    \centering
    \resizebox{\hsize}{!}{\includegraphics{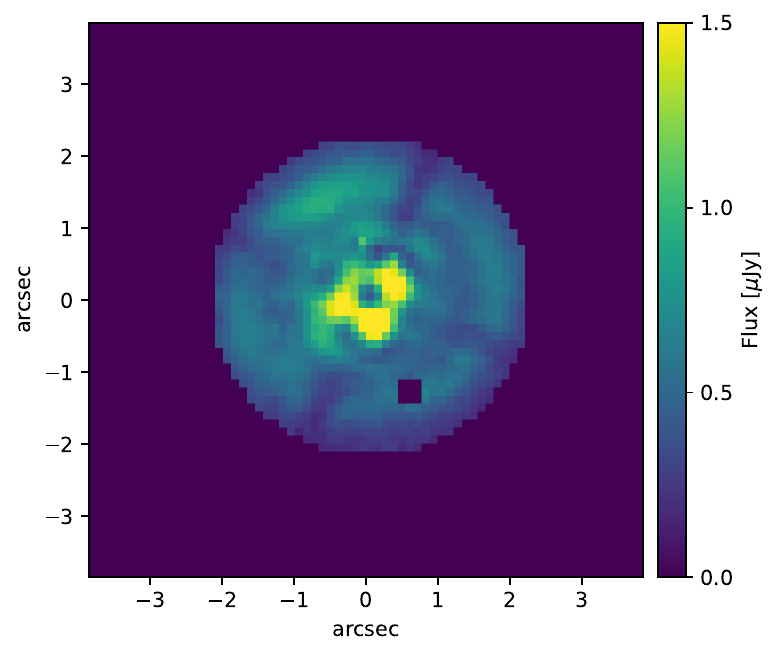}}
    \caption{Aperture mask used for the model fitting procedure and for extracting the photometry. The flux is given in $\mu$Jy.}
    \label{fig:mask_noasymmetry}
\end{figure}

The mask shown in Fig.~\ref{fig:mask_noasymmetry} corresponds to the aperture used to fit the data, as described in Sect.~\ref{section:model_2_belts}. The NE asymmetry is left unmasked, allowing the model to account for the observed brightness enhancement through forward-scattering.

\section{Posterior distributions}
\begin{figure*}
    \centering
    \resizebox{\hsize}{!}{\includegraphics{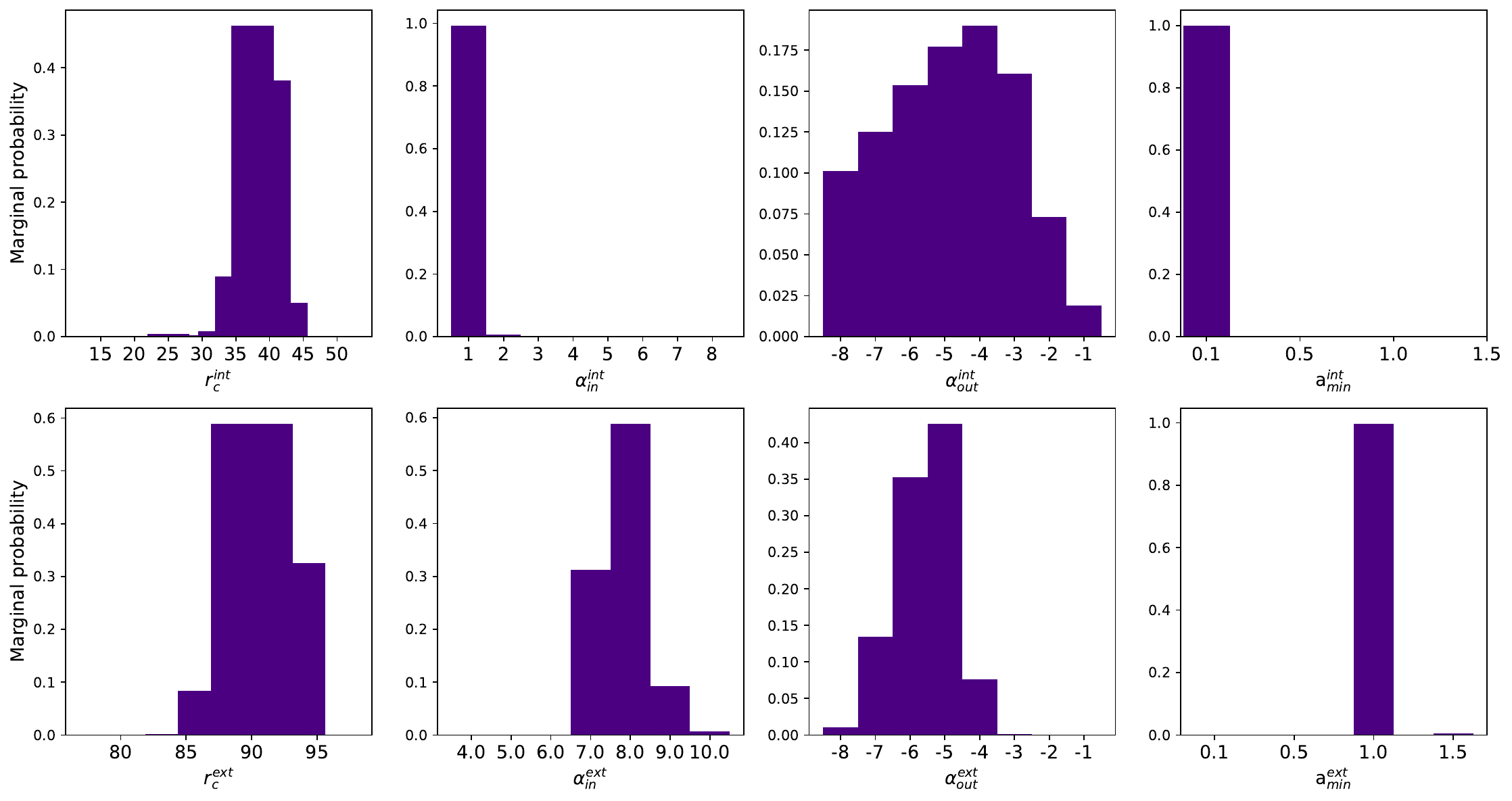}}
    \caption{Posterior distributions for the inner belt (top) and the outer belt (bottom).}
    \label{fig:posterior_nomask_asymmetry}
\end{figure*}

Figure \ref{fig:posterior_nomask_asymmetry} shows the posterior distributions for both inner (top panels) and outer belts (bottom panels). Each model of the grid was assigned a weight proportional to $\exp(-\chi^2/2$). One-dimensional posterior distributions were then obtained by marginalizing over all parameters except the parameter of interest. As an example, the posterior distribution of the characteristic radius of a belt $r_c$, was computed as
:
\begin{equation}
P(r_c^{\rm ext}|D)
\propto
\sum_{\alpha_{\rm in}}
\sum_{\alpha_{\rm out}}
\exp\!\left(-\frac{\chi^2(r_c^{\rm ext},
\alpha_{\rm in},
\alpha_{\rm out})}{2}\right).
\end{equation}
where D are the data and $\theta$ the set of ($\alpha_{out}$, $\alpha_{in}$).

\section{Degeneracy between $\alpha_{in}$ and the radius of the inner belt}

\begin{figure*}
    \centering
    \resizebox{\hsize}{!}{\includegraphics{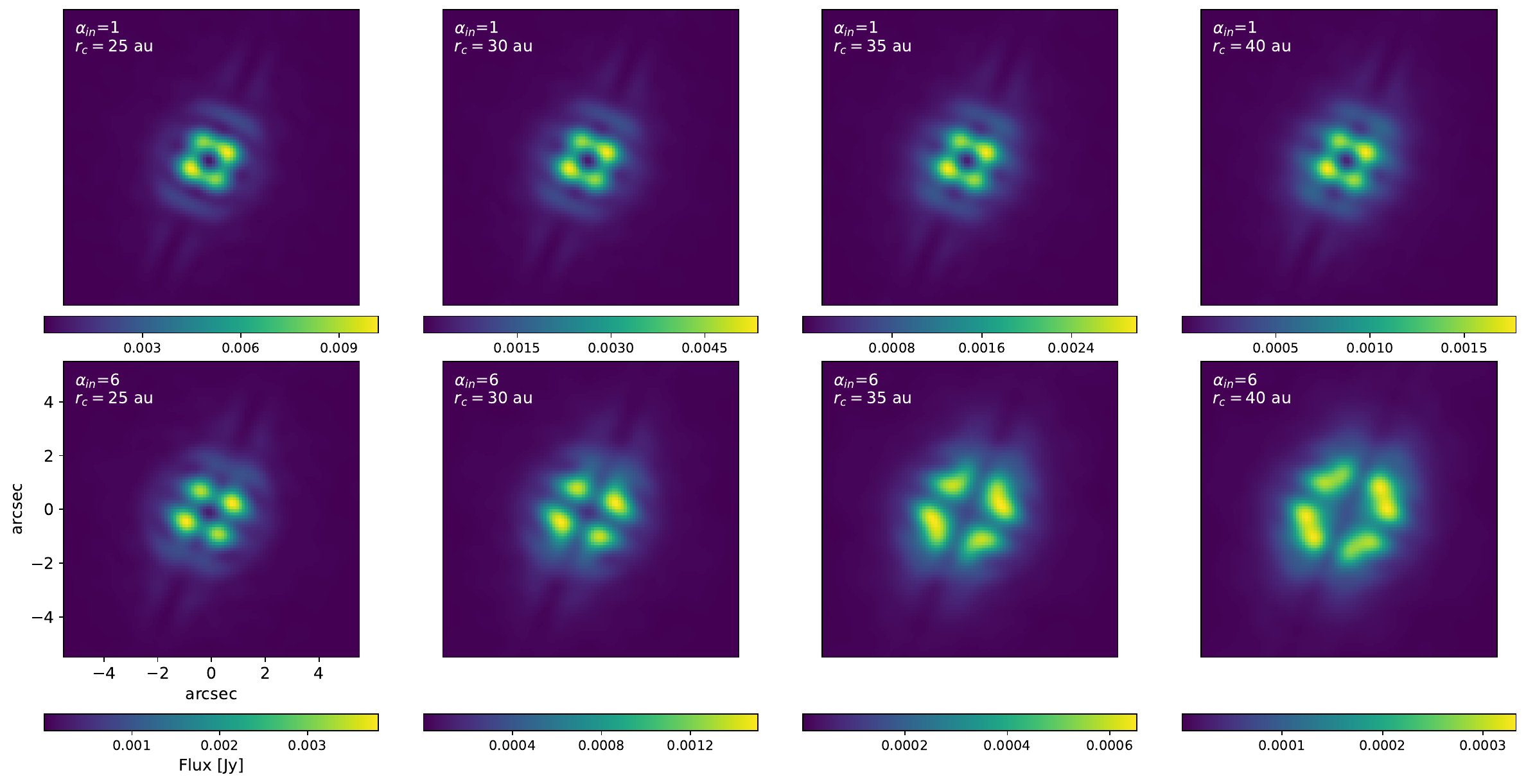}}
    \caption{Coronagraphic simulations of the inner belt. \textbf{Top: } The inner slope is set to $\alpha_{in}$=1 and the radius varies from 25 au to 40 au. \textbf{Bottom:} The inner slope is set to $\alpha_{in}$=6, and the radius ranges from 25 to 40 au. For all simulations, the outer slope is fixed to $\alpha_{out}$=-4. The fluxes are given in Jy.}
    \label{appendix:panel_radius_alphain}
\end{figure*}

\section{Effect of the grain composition on the derived disk mass}
\label{appendix:composition_mass}
{In our study, we used grains composed of silicates, whereas \cite{Xie+2025} reported evidence of ice grains and a large amount of FeS in the outer belt. However, since our MIRI coronagraphic data provide a single photometric point, the geometry of the model is constrained by the spatial distribution of the disk emission. We therefore assume that the grain composition does not significantly affect the disk morphology. Instead, the composition affects the optical properties of the grains, their temperature (see Fig. \ref{fig:TvsAmin}) and therefore the derived mass of the disk.}

\noindent
{To assess the impact of the grain composition on our results, we tested a more complex mixture motivated by the composition reported in \cite{Xie+2025}. We mixed FeS \citep{Kranhold+2026} and water ice \citep{Hudgins+1993} in volume fractions of 40\% and 60\%, respectively, using the Bruggeman rule \citep{Bruggeman+1935}. We computed a model with the best-fitting parameters obtained with astrosilicate grains (see Tab.\ref{tab:best_params}), keeping the grain size distribution fixed. For this mixture, the ratio of scattered-light to thermal emission at 11.4 $\mu$m decreases from 0.9 for astrosilicates to 0.044. Following the same procedure as described in Sect. \ref{section:model_2_belts}, we find that the dust mass required to reproduce the observed flux is lower by a factor of $\sim$26 for the mixture than for the astrosilicates, assuming the same grain size distribution. However, the derived mass is also degenerate with the minimum grain size. Since the grain temperature depends on both composition and size, a change in composition can be compensated by a change in the minimum grain size. As shown in Fig. \ref{fig:TvsAmin}, FeS-water ice grains with a size of $\sim$2 $\mu$m have a temperature similar to that of $\sim$0.3 $\mu$m astronomical silicate grains. Therefore, if we use the iced mixture with a larger minimum grain size of 2.0 $\mu$m, we derived a dust mass consistent with that obtained with astronomical silicates (see Sect.\ref{section:disk_params}). Finally, with a single photometric point, composition, grain size distribution and total mass cannot be disentangled. The dust masses reported in this work should therefore be considered strongly model-dependent.}

\section{Results of the minimisation fixing the minimum grain size to 0.1\,$\mu$m}
\label{appendix:case_asymmetry}

\begin{figure*}
    \centering
    \resizebox{\hsize}{!}{\includegraphics{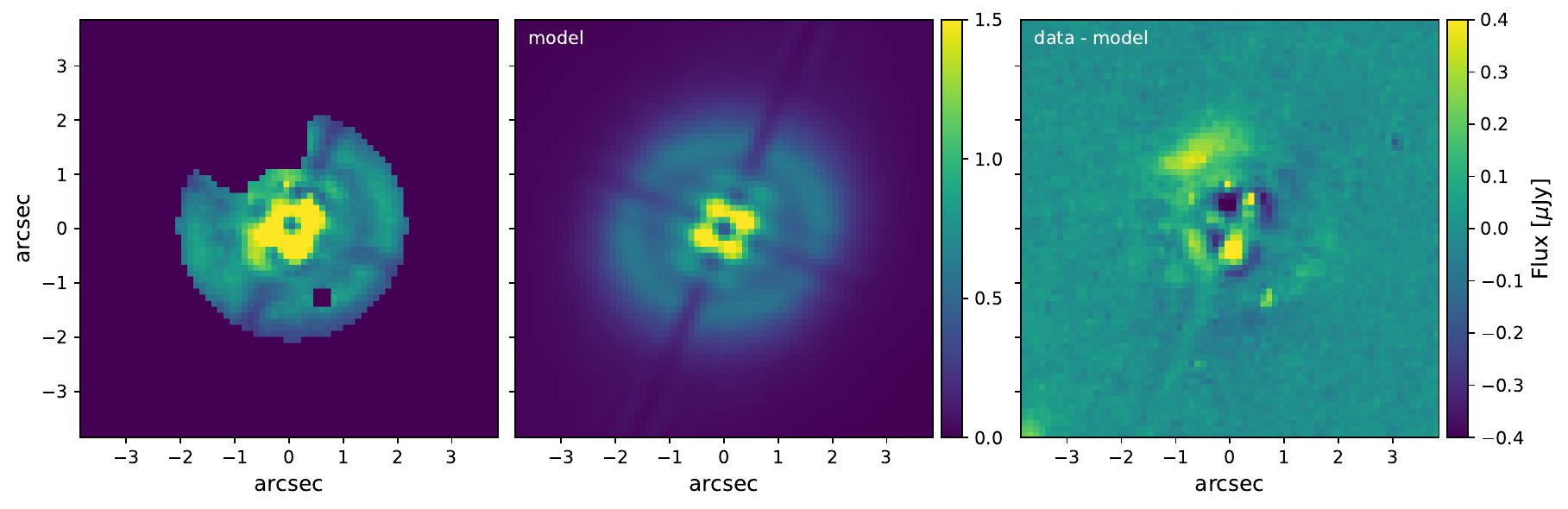}}
    \caption{\textbf{Left :} Aperture mask used for the model fitting procedure, fixing the minimum grain size of the outer belt to 0.1 $\mu$m. \textbf{Middle :} Combined model of the inner and outer belts with the lowest $\chi^2$ value. \textbf{Right :} Residual map between the data and the best model. The colorbar is scaled to show the additional features. The flux is given in $\mu$Jy. North is up, east is left.}
    \label{fig:mask_asymmetry}
\end{figure*}

\begin{table}
    \centering
    \caption{Best-fit parameters obtained from the $\chi^2$ minimization for the inner and outer belts with a$_{min}$ fixed to 0.1\,$\mu$m.}
    \begin{tabular}{@{\extracolsep{5pt}}cccc@{}} 
        \hline 
        \hline \\ [-1.5 ex]
        \\ [-1.5 ex]
        Parameters & Inner belt & Outer belt \\ 
        \hline \\ [-1.5 ex]
        $r_c$  [au] & 37.5 & 87.5 \\
        \ain & 1 & 9 \\
        \aout & -1 & -3 \\
        a$_{min}$ [$\mu$m] & 0.1 & 0.1\\
        \hline \\ [-1.5 ex]
        Transmission & 0.35 & 0.81 \\
        Absolute flux [mJy] & 4.2 & 3.1 \\
        \hline \\ [-1.5 ex]
        $\chi^2$ & 1.4 & - \\
        \hline
    \end{tabular}
    \tablefoot{The absolute flux of the disk and the transmission through the coronagraph are also reported. The $\chi^2$ value corresponds to the best-fit model.}
    \label{tab_app:best_params_case2}
\end{table}

\begin{figure*}
    \centering
    \resizebox{\hsize}{!}{\includegraphics{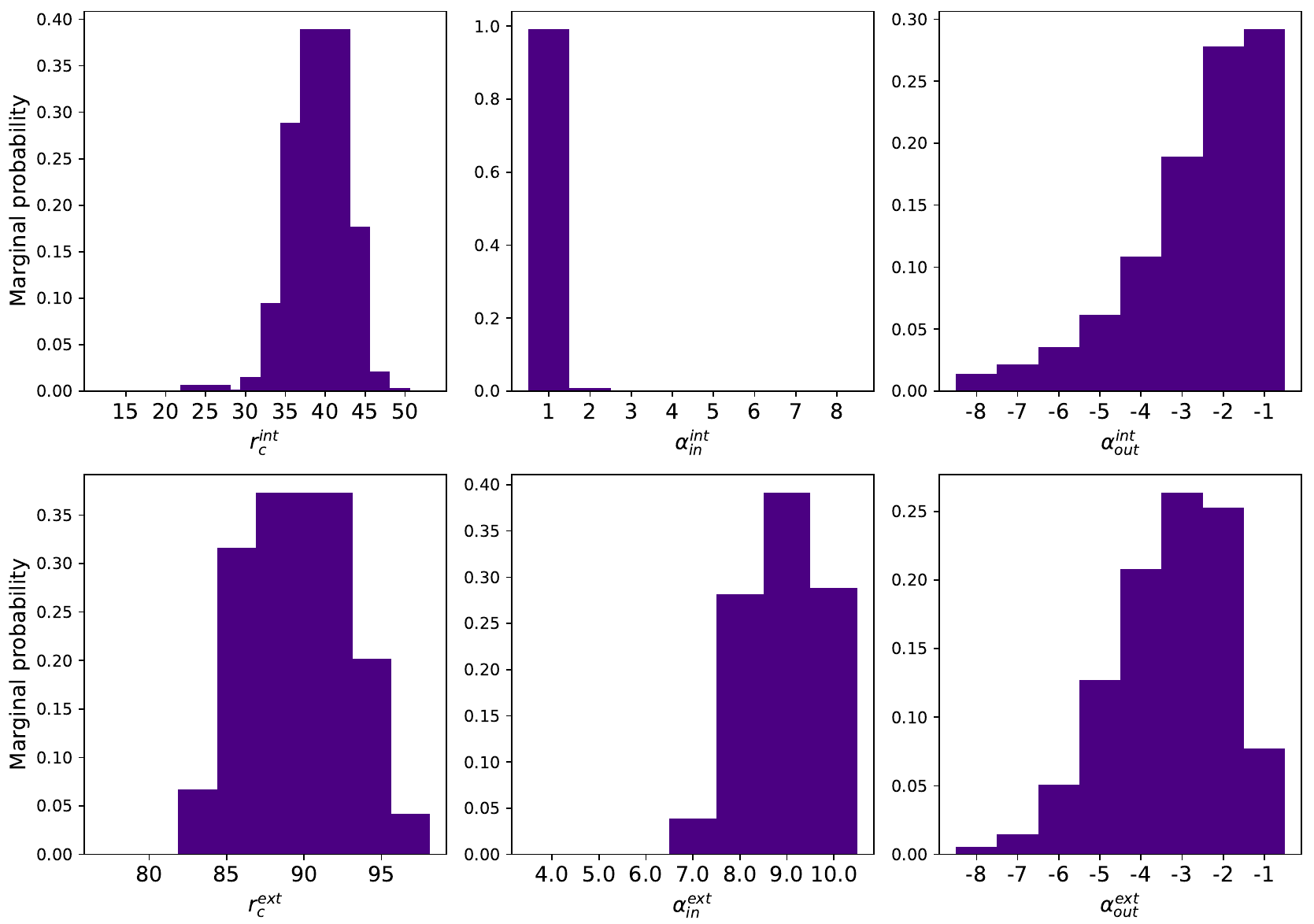}}
    \caption{Posterior distributions for the inner belt (top) and the outer belt (bottom) with the minimum grain size fixed to 0.1\,$\mu$m.}
    \label{fig:posterior_mask_asymmetry}
\end{figure*}

\newpage
\clearpage

\section{Offset in the raw coronagraphic data}
\begin{figure}[H]
    \centering
    \resizebox{\hsize}{!}{\includegraphics{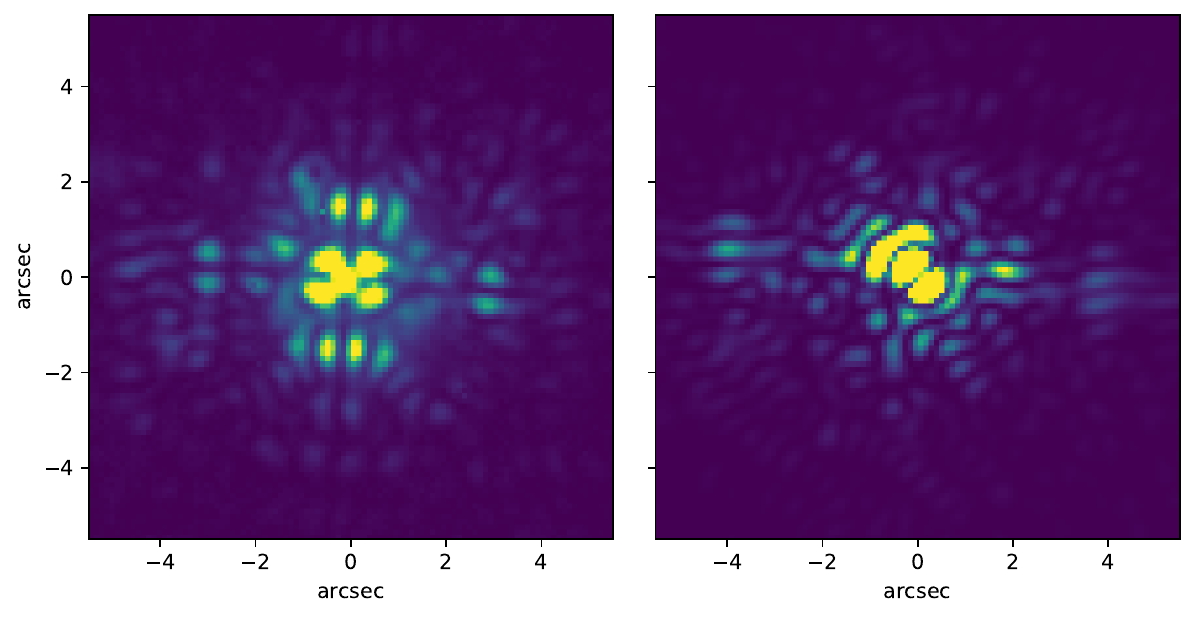}}
    \caption{Raw coronagraphic image of HD\,181327 after bad pixel correction (left), compared to a simulated image shifted by $\mathrm{x=0.11}$\arcsec (1 pixel) and $\mathrm{y=-0.11}$\arcsec (-1 pixel), as described in Sect. \ref{Sect:Model} (right)}
    \label{fig:raw_data}
\end{figure}

\section{Simulation of the dither required to reproduce the asymmetry close to center}

\begin{figure}[H]
    \centering
    \resizebox{\hsize}{!}{\includegraphics{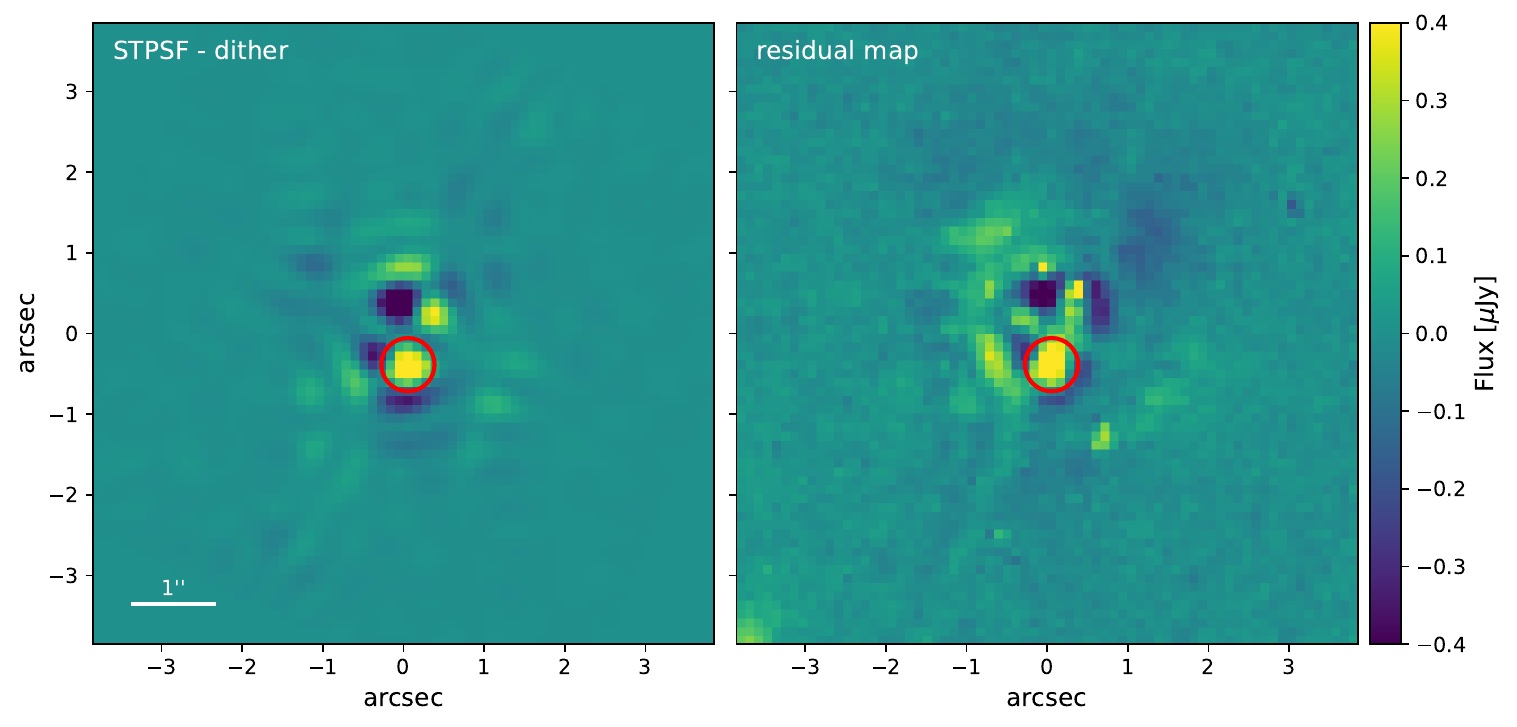}}
    \caption{\textbf{Left :} \texttt{STPSF} coronagraphic image reproducing the bright spot indicated in the red circle. \textbf{Right :} Residual map obtained after subtracting the best-fit model (Sect. \ref{Sect:Model}) showing the observed central asymmetry within the red circle.}
    \label{appendix:simu_dither}
\end{figure}

\section{Flux of the candidate companion s1}

\begin{figure}[H]
    \centering
    \resizebox{\hsize}{!}{\includegraphics{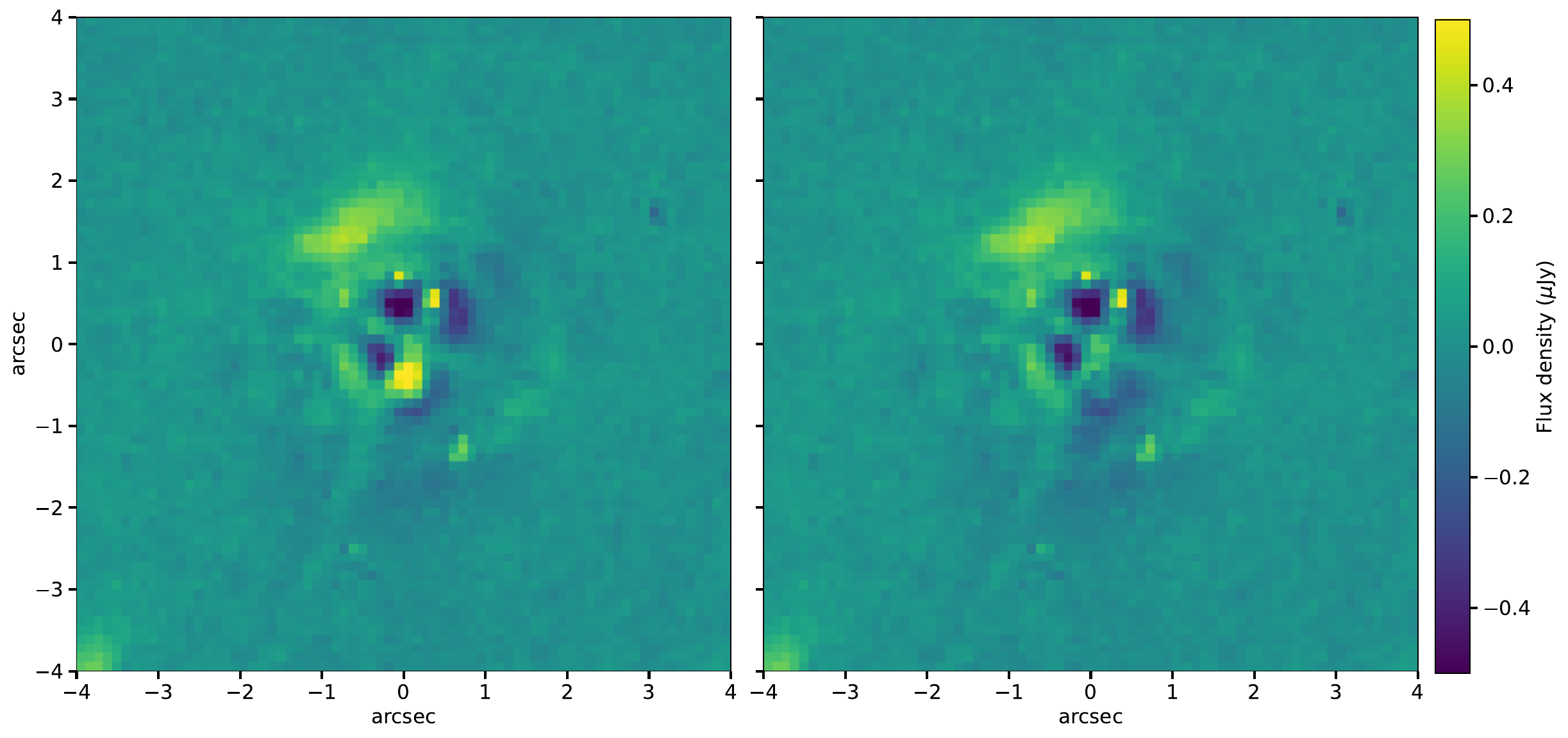}}
    \caption{Image of the residuals after removing the best disk model (left), and subtracting the point source model (right). North is up, east is to the left.}
    \label{appendix:s1_residuals}
\end{figure}

\end{appendix}

\end{document}